\documentclass[11pt,letterpaper,preprintnumbers]{article}
\pdfoutput=1

\usepackage[T1]{fontenc}
\usepackage[utf8]{inputenc}
\usepackage{lmodern}

\usepackage{graphicx,array}
\usepackage[dvipsnames]{xcolor}
\usepackage{colortbl}
\usepackage{ulem}
\usepackage{slashed}
\usepackage{latexsym}
\usepackage{amssymb, amsmath}
\usepackage{slashed}
\usepackage{bm}
\usepackage[numbers,sort&compress]{natbib}
\usepackage{bm,relsize}
\usepackage{mathrsfs}
\usepackage{hyperref}
\usepackage{cancel}
\usepackage[all]{hypcap}
\usepackage{subcaption}
\usepackage[font=small,labelfont=bf,labelsep=period]{caption}
\usepackage{adjustbox}
\usepackage{placeins}
\usepackage{pdfcomment}

\newcommand{\preprint}[1]{%
    \begin{flushright}
        \small #1
    \end{flushright}
}

\definecolor{darkblue}{rgb}{0,0.1,0.5}

\hypersetup{
    colorlinks=true,         
    linkcolor=darkblue,      
    citecolor=BrickRed,      
    filecolor=magenta,       
    urlcolor=MidnightBlue    
}

\newcommand{\cH}{\mathcal{H}}
\newcommand{\DM}{\chi}
\newcommand{\DE}{\varphi}
\newcommand{\D}{D}
\newcommand{\lm}{\mathcal{M}}

\let\caron\v   
\DeclareRobustCommand{\v}[1]{\ifmmode\boldsymbol{#1}\else\caron{#1}\fi}
\newcommand{\p}{\xi}

\renewcommand{\arraystretch}{2}

\begin{document}


\begin{flushright}

\preprint{MIT-CTP/6179}

\end{flushright}
\vspace{.6cm}
\begin{center}
{\LARGE \bf 
Phantom Dark Energy from Evolving Dark Matter Mass \\ in light of Cosmological Data
}\\
\bigskip\vspace{1cm}
{
Lorenzo La Penna$^{a,c}$, \large Alessio Notari$^{b}$, Michele Redi$^c$, 
Anton Chudaykin$^{d}$,
Mikhail M. Ivanov$^{e}$,
Oliver~H.\,E.~Philcox$^{f,g}$ 
}
\\[7mm]
{\it \small
$^{a}$Dipartimento di Fisica e astronomia, University of Florence, Via Sansone 1, I-50019, Sesto Fiorentino, Italy\\
$^{b}$Dipartimento di Fisica, Sapienza University of Rome and INFN, Piazzale Aldo Moro 2, I-00185, Italy\\
$^{c}$INFN Sezione di Firenze, Via G. Sansone 1, I-50019 Sesto Fiorentino, Italy\\
$^{d}$Ru\dj er Bo\v{s}kovi\'c Institute, Bijeni\v{c}ka cesta 54, 10000 Zagreb, Croatia\\
$^{e}$Center for Theoretical Physics – a Leinweber Institute,
Massachusetts Institute of Technology, Cambridge, MA 02139, USA\\
$^{f}$Leinweber Institute for Theoretical Physics at Stanford, 382 Via Pueblo, Stanford, CA 94305, USA\\
$^{g}$Kavli Institute for Particle Astrophysics and Cosmology, 382 Via Pueblo, Stanford, CA 94305, USA\\
}
\end{center}

\vspace{.2cm}

\centerline{\bf Abstract} 
\begin{quote}

We constrain interacting dark-sector models in which a canonical quintessence field controls the dark-matter mass. We reconstruct models whose background expansion exactly matches the Chevallier–Polarski–Linder (CPL) parametrization, including effective phantom crossing, while the physical scalar remains non-phantom. The interaction modifies cosmological perturbations, allowing structure growth and CMB lensing to distinguish these models from their matched CPL backgrounds. Using CMB temperature, polarization and lensing measurements, \textsc{DESI} baryon acoustic oscillations, \textsc{DES-Dovekie} supernovae, and \textsc{DESI DR1} full-shape galaxy clustering, we find that a decrease of the dark matter mass at redshift $z\sim {\cal O}(1)$ achieves essentially the same best-fit likelihood as CPL, with $\Delta\chi^2\approx -15$ relative to $\Lambda$CDM. Its best-fit dark matter mass decreases by approximately 6\% relative to recombination, whereas a mass  linearly decreasing with the scale factor gives a poorer fit. Full-shape data substantially tighten the coupling and clustering-amplitude constraints while changing the relative fit improvement only modestly. An explicit scalar-field model with a smooth step mass provides a comparably good fit.

\end{quote}

\vfill
\noindent\line(1,0){188}
{\scriptsize{ \\ E-mail:\texttt{  \href{mailto:lorenzo.lapenna@unifi.it}{lorenzo.lapenna@unifi.it}, 
\href{mailto:alessio.notari@uniroma1.it}{alessio.notari@uniroma1.it},
\href{mailto:michele.redi@fi.infn.it}{michele.redi@fi.infn.it},
\href{mailto:Anton.Chudaykin@unige.ch}{Anton.Chudaykin@unige.ch},\\
\href{mailto:ivanov99@mit.edu}{ivanov99@mit.edu},
\href{mailto:ohep2@cantab.ac.uk}{ohep2@cantab.ac.uk}}}}

\newpage

\tableofcontents


\section{Introduction}\label{sec: intro}

Recent Baryon Acoustic Oscillations (BAO) measurements from the Dark Energy Spectroscopic Instrument (\textsc{DESI}) \cite{DESI:2024mwx,DESI:2025zgx}, when combined with type Ia supernovae (SN) \cite{Brout:2022vxf, Rubin:2023jdq, DES:2024jxu} and Cosmic Microwave Background (CMB) data \cite{Planck:2018vyg}, have provided intriguing hints of a time-dependent Dark Energy (DE) equation of state (EoS), rather than a pure cosmological constant. One of the simplest realizations of dynamical DE is quintessence, a minimally coupled scalar field with a canonical kinetic term \cite{Tsujikawa:2013fta}. Such models can improve cosmological fits with respect to $\Lambda$CDM \cite{Notari:2024rti, Shajib:2025tpd, DESI:2025fii}.
A stronger preference for evolving DE is however obtained within the phenomenological Chevallier-Polarski-Linder (CPL) parametrization \cite{Chevallier:2000qy, Linder:2002et}, commonly referred to as the $w_0w_a$CDM model. In this scenario, the DE EoS $w_{\rm DE} = w_0 +w_a (1-a)$ can cross the phantom divide, from $w_{\rm DE} <-1$ in the past to $w_{\rm DE} >-1$ today, in the parameter region $w_0 + w_a <-1$ and $w_0 >-1$, which is indeed favored by current cosmological data \cite{DESI:2025fii}.
Such a phantom crossing cannot be realized within standard quintessence, as a phantom EoS would require a kinetic term with the wrong sign, giving rise to ghost instabilities.
Even more general scalar field theories with non-canonical kinetic terms, known as k-essence, generically suffer from instabilities when crossing the phantom divide \cite{Vikman:2004dc, Dubovsky:2005xd}.
These difficulties can be overcome in effective scalar field theories including higher derivative operators \cite{Creminelli:2006xe, Creminelli:2008wc}, although the existence of a UV completion is in general subject to additional constraints arising from the positivity of scattering amplitudes \cite{Adams:2006sv, Bellazzini:2017fep, Creminelli:2022onn}. Stable realizations of an effective phantom crossing have also been proposed within modified gravity theories, where the scalar field is non-minimally coupled to gravity \cite{Deffayet:2010qz, Ye:2024ywg, Wolf:2024stt, Tsujikawa:2025wca, Ye:2026yqk}.

In this work we explore an alternative possibility where Dark Matter (DM) and DE interact through a field-dependent DM mass, comparing the effective CPL model \cite{LaPenna:2026avs} with data. Such Coupled Dark Energy (CDE) models have received renewed attention after \textsc{DESI} data releases, as energy exchange between the two dark components can give rise to an effective phantom EoS while preserving the canonical dynamics of the DE scalar field \cite{Huey:2004qv, Das:2005yj, Toomey:2025yuy}. 
Phenomenological parametrizations of the energy-momentum exchange between DM and DE have recently been investigated in light of \textsc{DESI} observations \cite{Giare:2024smz, Silva:2025hxw}. At the microscopic level, such interactions can arise from a field-dependent DM mass, as in coupled quintessence models \cite{Wetterich:1994bg, Farrar:2003uw, Amendola:1999er}.
The cosmological implications of the associated dark fifth force have been extensively studied \cite{Archidiacono:2022iuu, Bottaro:2023wkd, Bottaro:2024pcb}. More recently, models with a varying DM mass have been investigated in light of observations \cite{Chakraborty:2025syu, Bedroya:2025fwh, Khoury:2025txd, Khoury:2026svx, Gomez-Valent:2026ept}, including analyses incorporating full-shape galaxy clustering information \cite{Obied:2026flz}.
While interactions in the dark sector can give rise to an apparent phantom crossing, simultaneously reproducing the observed expansion history and the growth of perturbations remains a non trivial requirement \cite{Linder:2025zxb}

In Ref. \cite{LaPenna:2026avs} we showed how to construct CDE models that reproduce a prescribed cosmological expansion history (see also \cite{Barros:2018efl} for a related approach). In particular, this procedure allows us to reproduce exactly the CPL background through a varying DM mass. In this construction, the effective DE equation of state $w_{\rm DE}$ and the time-dependent mass profile of DM are taken as inputs, from which we can reconstruct the potential and the field-dependent mass function that reproduce them. Consistency of the theory requires that the physical DE equation of state remains non-phantom, $w_\DE>-1$, placing restrictions on the variation of the DM mass that is otherwise a free function.
While by construction the background evolution is identical to CPL, perturbations get modified. In this work we will then explore how different time-dependent mass shapes affect observables.
In particular, for the mass profiles considered, the interaction leads to a scale invariant enhancement of the linear matter power spectrum on sub-horizon scales as in other fifth force scenarios \cite{Clini:2026kdj}. This motivates a joint analysis of CMB observations and  full-shape (FS) galaxy clustering data to search for such interactions in the dark sector.

We perform a Bayesian analysis including BAO, SN, CMB (including lensing) and also full-shape information from \textsc{DESI} \cite{DESI:2024jxi}. Our analysis is based on the standard EFTofLSS approach \cite{Carrasco:2012cv,Ivanov:2022mrd} analyzed with the likelihood presented in \cite{Chudaykin:2025aux} (see also \citep{DESI:2024jxi}). 

Our results show that, while there is preference for a decreasing DM mass with FS information, the fit is mostly driven by SN and CMB data. Indeed we obtain that the preferred parameter space is the one that can better reproduce the effective CPL background compatible with the requirement of avoiding phantom crossing.
As also argued in references \cite{Chudaykin:2025lww, Ivanov:2026dvl, Chudaykin:2026nls}, FS data provide an independent measurement of the matter fraction $\Omega_m$, helping to break degeneracies with other cosmological parameters. For evolving DE models, this additional information tightens parameter constraints without necessarily improving the fit significantly. In our analysis, the reduced BAO preference for evolving DE is compensated by a better fit to other datasets, particularly SN and high-$\ell$ CMB.

Beyond primary anisotropies, CMB data are also particularly relevant in constraining both early matter-dominated and late-time evolution of the DM mass through CMB lensing and Integrated Sachs-Wolfe effect (ISW).
For the considered parametrizations, if the mass is allowed to decrease linearly with the scale factor at all relevant times, the preference over $\Lambda$CDM is significantly weaker than for CPL. Allowing instead for a sharp late-time transition gives a best-fit as good as that of $w_0w_a$CDM, with a comparable preference over $\Lambda$CDM.
This result gives then an exact, well defined, realization of CPL that is supported by a wide variety of cosmological data.

The paper is organized as follows. In section \ref{sec: theory} we review the theoretical framework of CDE with a time-varying DM mass. In section \ref{sec: analysis} we describe the adopted mass profiles, datasets and methodology of the statistical analysis, presenting our main results in section \ref{sec: results}. In section \ref{sec: FS consistency test} we investigate the information carried by FS data by considering different scale cuts and a simplified likelihood based on the $f \sigma_{s8}(z)$ \textsc{ShapeFit} parameterization. In section \ref{sec: tanh} we study an explicit scalar field realization of a late-time transition in the DM mass. Finally, we draw our conclusions in section \ref{sec: conclusion} and also provide supplementary material for technical discussions in the appendices. In appendix \ref{app: analytic derivations} we review the linear perturbation equations and provide analytical solutions during matter domination, while in appendix \ref{app: FS} we assess the validity of the approximations adopted in our EFTofLSS analysis, focusing on additional bias operators and corrections to the standard EdS kernels.

\section{CDE with time-varying DM mass}\label{sec: theory}

In this section we briefly review the theoretical framework developed in \cite{LaPenna:2026avs}, to which we refer for further details. 

We consider a dark sector composed of non-relativistic DM and DE that exchange energy-momentum with each other but interact with the visible sector only gravitationally. We assume DE to be described by a canonical scalar field minimally coupled to gravity.
The action of the dark sector, denoted with subscript $\D$, is then given by
\begin{equation}\label{eq: dark action}
    S_\D = \int d^4 x\, \sqrt{-g} \Big[ -\frac{1}{2} g^{\mu \nu} \partial_\mu \DE \partial_\nu \DE - V(\DE) + \mathcal{L}_\DM(\DM,\DE) \Big]\, ,
\end{equation}
where the explicit dependence of the DM Lagrangian $\mathcal{L}_{\DM}$ on $\DE$ accounts for the interaction.  The microscopic nature of DM is not relevant for our purpose and in practice we can assume that it is described as a collection of non-relativistic particles with a field-dependent mass, whose worldline action is given by
\begin{equation}\label{eq: world-line action DM}
    S_\DM = - \int d \lambda \, m_\DM (\DE) \sqrt{-g_{\mu \nu} \frac{dx^\mu}{d\lambda} \frac{dx^\nu}{d\lambda} }\, ,
\end{equation}
for an arbitrary parameter $\lambda$ along the worldline.
Action \eqref{eq: world-line action DM} determines the energy-momentum exchange once the form of the DM mass, $m_\DM(\DE)$, is given.
Denoting with $J_\nu$ the four-vector current describing the interaction, we can write energy-momentum conservation as
\begin{equation}\label{eq: energy-momentum conservation DM-DE}
     \nabla_\mu T^{\mu}_{\DM , \nu} = -\nabla_\mu T^{\mu}_{\DE, \nu}=J_\nu\,,
\end{equation}
where $T^\mu_\nu$ of each species is the stress-energy tensor that takes the form of the one of a perfect fluid
\begin{equation}\label{eq: stress-energy tensor PF}
    T^\mu_\nu = (\rho + p) u^\mu u_\nu + p \, \delta^\mu_\nu\, .
\end{equation}
Here $\rho$ and $p$ denote the energy density and pressure respectively, while $u^\mu$ is the four-velocity, normalized as $u^\mu u_\mu = -1$.
The labels $\DM$ and $\DE$ refer to DM and DE respectively. The former is assumed to be a pressureless fluid at all times
\begin{equation}\label{eq: pressure DM}
    p_\DM = 0 \, .
\end{equation}
Equations \eqref{eq: energy-momentum conservation DM-DE} ensure the conservation of the total dark sector stress-energy tensor. For the interaction induced by the field-dependent DM mass in equation \eqref{eq: world-line action DM}, the interaction current is given by
\begin{equation}\label{eq: four-vector current}
    J_\nu = T_\DM \frac{\partial \ln m_\DM(\varphi)}{\partial \DE} \partial_\nu \DE\, ,
\end{equation}
with $T_\DM = T^\mu_{\DM,\mu}$ being the trace of the DM stress-energy tensor, which reduces to $T_\DM = - \rho_\DM$. Importantly, equation \eqref{eq: four-vector current} holds at the classical level also beyond linear perturbation theory.


\begin{table}[t]
    \centering
    \renewcommand{\arraystretch}{1.5}
    \begin{tabular}{cl}
        \hline\hline
        \rowcolor{gray!16}
        Symbol & Meaning \\
        \hline
        $\mathrm{DM}$ & Effective decoupled dark matter \\
        $\mathrm{DE}$ & Effective decoupled dark energy \\
        $\DM$ & Physical interacting dark matter \\
        $\DE$ & Physical interacting dark energy \\
        $\mathrm{eff}$ & Quantities evaluated in the effective decoupled cosmology \\
        \hline\hline
    \end{tabular}
    \caption{Summary of the notation adopted throughout this work.
    The superscript ``eff'' is used whenever the distinction between
    the effective and physical cosmologies is not already specified
    by the species label. Otherwise, quantities refer to the physical
    interacting cosmology.}
    \label{tab:notation}
\end{table}

In the following, it is convenient to adopt a fluid description instead of the field approach, exploiting the correspondence between perfect fluids and scalar fields \cite{Garriga:1999vw, Faraoni:2012hn}. We will then be able to write the system of coupled differential equations in terms of fluid variables, density contrast and velocity, that will better serve to match the required background cosmology.
Once the mean background functional form of the mass is specified, together with the background expansion $H(a)$, its fluctuations follow without introducing any additional information so that the entire dynamics is fully determined by specifying the homogeneous and isotropic behaviour. This is important as, on the background configuration, the quintessence field depends only on time, allowing us to directly parametrize the time dependence of the mass without specifying the particle physics realization. This, although being qualitatively different from the standard literature, is particularly useful to study phenomenological implications of CDE models \cite{Goh:2022gxo}.

Expanding eqs.~\eqref{eq: energy-momentum conservation DM-DE} together with \eqref{eq: four-vector current} around their homogeneous and isotropic configuration with FLRW metric, we can write the background energy-momentum conservation as
\begin{equation}\label{eq: background conservation DM-DE}
\begin{aligned}
    \rho'_\DM + 3 \cH \rho_\DM &= {\cal M} \rho_\DM\, ,\\
    \rho'_\DE + 3 \cH (1 + w_\DE) \rho_\DE &= -{\cal M} \rho_\DM\, ,
\end{aligned}
\end{equation}
where primes denote derivatives with respect to conformal time $\eta$, $\cH = a'/a$ is the conformal Hubble rate of expansion and we defined
\begin{equation}
{\cal M}= \frac{\partial \ln m_\DM (\varphi(\eta))}{\partial \eta}
\end{equation}
This quantity controls all the deviations from decoupled quintessence models. At the level of background evolution it has a similar effect to Hubble friction but it also controls all the modifications to perturbations.  As shown in \cite{LaPenna:2026avs} this allows to reproduce exactly the background of decoupled species, avoiding phantom instabilities. 
Our interest for the present work will focus on the $w_0 w_a$CDM effective background that we will assume for the Bayesian analysis, but the procedure is general. 

To see how this works we denote by $\rho_{\rm DM}$ and $\rho_{\rm DE}$ the energy densities of the decoupled sectors.
The DM energy density reads,
\begin{equation}\label{eq: DM background density}
    \rho_\DM(a) = \rho_{\rm DM}(a)g_\chi(a)\,,~~~~~~~~~~~~~~~~~~ g_\chi(a)\equiv\frac{m_\DM(\varphi(a))}{m_{\DM, \star}}\, ,
\end{equation}
where $\rho_{\rm DM} = \rho_{c,0} \, \Omega_{\rm DM} a^{-3}$ and $\rho_{c,0} = 3 H_0^2 M_p^2$ is the critical density today.
The normalization $m_{\DM,\star}$ is irrelevant for the discussion.
The physical DM fraction is thus given by
\begin{equation}\label{eq: physical DM abundance vs effective}
    \Omega_\DM = \Omega_{\rm DM} g_\chi(1)\,,
\end{equation}
at the present time.
CMB measurements on the DM abundance at recombination, however, suggest that any deviations from the standard CDM evolution should happen at later times \cite{Hu:1995en, Hu:2001bc, Haridasu:2020xaa}. Due to this we demand
\begin{equation}\label{eq: early times mass}
    g_{\chi}(0) = 1\,,
\end{equation}
This choice ensures that DM behaves in the standard way at early times, including perturbations. As a consequence the primary contributions to CMB acoustic peaks remain unchanged compared to the decoupled scenario. However late time effects, such as CMB weak lensing and Integrated Sachs-Wolfe effect,  will be modified significantly in CDE models.

The DE energy density is determined by requiring that the background of decoupled species be reproduced. One finds,
\begin{equation}\label{eq: DE energy density}
    \rho_\DE(a) = \rho_{\rm DE}(a) + \rho_{\rm DM}(a) \Big[ 1 - g_\chi(a) \Big]\, ,
\end{equation}

which implies the equation of state,
\begin{equation}
    w_\DE(a) = w_{\rm DE}(a) \Big[ 1 + \frac{\rho_{\rm DM}(a)}{\rho_{\rm DE}(a)} \Big( 1 - g_\chi(a) \Big) \Big]^{-1}\, ,
\end{equation}
where $w_{\rm DE}$ is the equation of state of the decoupled sector. This is the key equation: even for $w_{\rm DE}<-1$ we can obtain a healthy DE sector with $w_\DE> -1$ provided that the DM mass is reduced compared to the decoupled scenario. 

As shown in the companion paper \cite{LaPenna:2026avs}, for any given expansion history and mass profile satisfying this condition, one can reconstruct the corresponding scalar field potential $V(\DE)$ and field-dependent mass $m_\DM(\DE)$. The procedure requires to solve for the scalar field evolution that is possible as long as $w_\DE>-1$. In this construction the phantom crossing is just apparent.

In Refs. \cite{Khoury:2025txd, Khoury:2026svx} the same class of CDE models was considered to reproduce an effective phantom DE with several differences. In particular, a different expansion history and DM  evolution is considered and tested against data that favors a non-monotonic time dependence of the mass. In this work we only focus on late-time modifications, avoiding primordial bounds as described above.

Following the reconstruction approach outlined and to remain agnostic about the underlying QFT, in this work we focus on reproducing the $w_0w_a$CDM background, for which
\begin{equation}\label{eq: CPL eff background}
\begin{aligned}
    & w_{\rm DE} = w_0 + w_a (1-a)\, ,\\
    & \rho_{\rm DE} = \rho_{c,0}\, \Omega_{\rm DE} \frac{e^{3w_a (a-1)}}{a^{3(1+w_0+w_a)}}\, ,
\end{aligned}
\end{equation}
with $\Omega_{\rm DE}$ being fixed by the closure condition $\Omega =\sum \Omega_I = 1$. 

Once the energy densities of the dark species are determined in terms of the known effective solution, we can compute the Hubble rate through the Einstein equations. Importantly the interaction does not  modify the expansion of the Universe as, by construction, $\cH=\cH_{\rm eff}$. We can then expand \eqref{eq: energy-momentum conservation DM-DE} with \eqref{eq: four-vector current} in perturbation theory. Linear order dynamics is reported in detail in appendix \ref{app: analytic derivations}. Following previous literature \cite{Bottaro:2023wkd, Bottaro:2024pcb, Clini:2026kdj} we neglect non-linear corrections in the EFTofLSS kernels, while properly including the leading linear dynamics in the growth rate of matter structures in the non-linear analysis.
We explicitly verified that this is a good approximation in appendix \ref{app: FS}.

\section{Statistical Inference}\label{sec: analysis}
In this section we present the main results of the analysis, reporting also the adopted mass profiles and the main settings used for the MCMC.

We focus on two benchmark scenarios: a mass that linearly decreases with the scale factor, labeled as ``linear", and a sharp late-time transition, labeled as ``late":
\begin{subequations}
\begin{align}
    & \text{CDE}_{\rm linear} \quad \Rightarrow \quad  g_\DM(a)= 1 - \alpha a\, ,\\
    & \text{CDE}_{\rm late} \hspace{0.25cm}\quad \Rightarrow \quad g_\DM(a) = 1 - \alpha \frac{a^4}{a^4 + a_t^4}\, .
\end{align}
\end{subequations}
The first one is motivated by its simplicity similarly to the CPL parametrization. The second choice effectively realizes a sharp transition that takes place at late times. This is suggested by the fact that the CPL equation of state given by \eqref{eq: CPL eff background} typically becomes non-phantom at $z\lesssim 0.5$, so that energy transfer can cease recently. On top of the $w_0, \, w_a$ parameters that determine the background, we have an additional parameter $\alpha$ that controls the fractional reduction of the DM mass and the transition scale, which we fix a priori to $a_t = 0.25$ for the CDE$_{\rm late}$ fits, so that the mass is constant at recombination and the transition is essentially complete before dark energy becomes relevant, as needed to mimic a phantom behaviour with a small mass variation.  Leaving $a_t$ free does not change our conclusions: it improves the fit
  only mildly without FS data, and not at all once FS data are included.


\begin{table}[htbp]
      \centering
      \footnotesize
      \setlength{\tabcolsep}{20pt}
      \renewcommand{\arraystretch}{1.35}
      \arrayrulecolor{black}
      \begin{tabular}{
          c!{\color{black!20}\vrule}
          c!{\color{black!20}\vrule}
          c
      }
          \hline\hline
          \rowcolor{gray!16}
          Parameter & $w_0w_a$CDM & CDE \\
          \hline\hline
  
          \arrayrulecolor{black!20}
  
          $\omega_b$        & --- & --- \\
          \hline
          $\omega_{\rm DM}$ & --- & --- \\
          \hline
          $100\theta_s$     & --- & --- \\
          \hline
          $\ln(10^{10}A_s)$ & --- & --- \\
          \hline
          $n_s$             & --- & --- \\
          \hline
          $\tau_{\rm reio}$ & $[0.004,\,+\infty)$ & $[0.004,\,+\infty)$ \\
  
          \arrayrulecolor{black}
          \hline
          \arrayrulecolor{black!20}
  
          $w_0$             & $[-3,\,1]$ & $[-1,\,0]$ \\
          \hline
          $w_a$             & $[-3,\,2]$ & $[-3,\,3]$ \\
          \hline
          $\alpha$          & ---        & $[0,\,0.5]$ \\
  
          \arrayrulecolor{black}
          \hline\hline
      \end{tabular}
      \caption{Flat priors on the sampled cosmological parameters for the
      $w_0w_a$CDM and CDE models. Dashes indicate the absence of explicit
      prior bounds (for $\alpha$ in $w_0w_a$CDM, that the parameter is absent).
      The first six parameters have the same priors in $\Lambda$CDM. We sample
      over the effective DM abundance $\omega_{\rm DM} = \Omega_{\rm DM} h^2$,
      leaving $\Omega_\DM$ as derived.}
      \label{tab: priors}
\end{table}

Both realizations can be reproduced by an explicit quintessence model. For example CDE$_{\rm late }$ is reproduced during matter domination by,
\begin{equation}\label{eq:early shape}
\begin{split}
m_\DM(\varphi)&=m_{\DM,*} \left(1 -\frac{4}{3}\frac {\Omega_{\rm DM}+\Omega_b }{\Omega_{\rm DM}} \frac {\varphi^2}{M_{\rm p}^2}\right)\, , \\
V(\varphi)&= \frac{1}{3^{1/4} \sqrt{2}} \left(\frac{\alpha}{a_t^4}\right)^{\frac 3 4}\rho_{c,0} \Omega_{\rm DM}\left(\frac {\Omega_{\rm DM}+\Omega_b} {\Omega_{\rm DM}} \right)^{\frac 1 4}\sqrt{\frac{\varphi}{M_{\rm p}}}\, .
\end{split}
\end{equation}
see \cite{LaPenna:2026avs} for the expressions for CDE$_{\rm linear}$.
The full potential is discussed in section \ref{sec: tanh}.
We note however that the explicit expressions of $V(\varphi)$ and $m_\DM(\varphi)$ are never needed in our analysis and this allows us to take $w_{\rm DE}(a)$ and $m_\DM(a)$ as input quantities.
As discussed in \cite{Bagherian:2026jxz} the coupling of DE to DM induces quantum correction to the quintessence potential. In the simplest case a natural particle physics model requires bosonic DM with $m_\chi<$ eV.

We performed the statistical inference of the model parameters using the publicly available Bayesian sampler \textsc{MontePython}\footnote{Version 3.6, from \href{https://github.com/brinckmann/montepython_public}{GitHub repository}.} \cite{Audren:2012wb, Brinckmann:2018cvx} in combination with a modified version of the Boltzmann solver \textsc{class-pt}\footnote{Based on \textsc{class} version 3, from \href{https://github.com/Michalychforever/CLASS-PT}{GitHub repository}.} \cite{Chudaykin:2020aoj} which extends the standard code \textsc{class} \cite{lesgourgues2011cosmiclinearanisotropysolving} within the framework of EFTofLSS to include non-linear dynamics.

We assume a single massive neutrino species with $m_\nu = 0.06$ eV and include BBN information through the \textsc{primat} table discussed in references \cite{Pitrou:2018cgg, Pitrou:2020etk}.
In addition to the flat priors reported in table \ref{tab: priors}, for the CDE models we impose the physical requirement $w_\DE > -1$ throughout the evolution.

\subsection{Datasets and Likelihoods}\label{sec: datasets}

The analysis was performed using the following datasets in different combinations.
\\

\textbf{CMB:} we used the high-$\ell$ \textsc{CamSpec} likelihood \cite{Rosenberg:2022sdy} for temperature and polarization angular power spectra (TT, TE, EE). The likelihood is based on the \textsc{npipe} calibration presented in \cite{Planck:2020olo}.
For low-$\ell$ angular power spectra we adopted the \textsc{SimAll} EE and \textsc{Commander} TT likelihoods from the official \textit{Planck} 2018 data release \cite{Planck:2019nip}.
\\

\textbf{CMB Lensing:} the analysis was made using weak gravitational lensing CMB measurements from the Atacama Cosmology Telescope\footnote{Public Likelihood available from \href{https://github.com/ACTCollaboration/act_dr6_lenslike}{GitHub: \textsc{ACT DR6 lenslike}}.} (\textsc{ACT DR6}) \cite{ACT:2023dou, ACT:2023kun}. We adopted the \texttt{actplanck\_baseline} variant, which combines the ACT DR6 and Planck PR4 CMB lensing measurements, with the settings appropriate for combination with primary CMB data~\cite{Carron:2022eyg}.
\\

\textbf{BAO:} we used data from \textsc{DESI DR2}\footnote{Public likelihood available from \href{https://github.com/LauraHerold/MontePython_desilike}{GitHub: \textsc{MontePython desilike}}} \cite{DESI:2025zgx} that include measurements of transverse comoving distance ($D_M/r_d$), Hubble distance ($D_H/r_d$) and also the volume-averaged distance ($D_V/r_d$) across five different tracer populations (BGS, LRG, ELG, QSO, Ly$\alpha$) spanning the redshift range $z \in [0.295,2.330]$.
\\

\textbf{SN:} data from type Ia supernovae have been taken from the updated analysis of \textsc{DES-Dovekie} \cite{DES:2025sig}. We implemented a \textsc{MontePython} likelihood based on the publicly available \textsc{CosmoSIS} repository\footnote{\href{https://github.com/des-science/DES-SN5YR}{GitHub repository here}.} code. In particular we also adopted analytical marginalization over the absolute magnitude $M$, such that no additional SN nuisance parameters need to be sampled.
\\

\textbf{Full-Shape:} we performed the analysis using full-shape information of the \textsc{DESI DR1} galaxy clustering dataset from \cite{DESI:2025fxa}. The likelihood adopted is based on that presented in reference \cite{Chudaykin:2025aux} that includes the hexadecapole in addition to the monopole and quadrupole of the redshift-space galaxy power spectrum up to one-loop. As shown in reference \cite{Chudaykin:2025lww}, the different treatment of EFT nuisance parameters allows to reduce prior-volume projection effects that are relevant for dynamical DE models such as $w_0w_a$CDM. We also used the Alcock-Paczynski (AP) rescaling of nuisance parameters that contribute to the linear galaxy power spectrum (see also \citep{Tsedrik:2025hmj}). We considered wavenumbers in the range $k\in[0.02,0.2]$ $h$Mpc$^{-1}$ and included $P_\ell$ for $\ell = 0,2,4$ but not the bispectrum monopole ($B_0$) in our analysis.

We adopted the conservative EFT priors of reference \cite{Chudaykin:2025aux}. For each of the six \textsc{DESI} tracers, we explicitly sampled the rescaled three bias parameters $b_1 \sigma_8,\,b_2 \sigma_8^2$ and $b_{\mathcal{G}_2} \sigma_8^2$, while analytically marginalizing over the remaining eight nuisance parameters associated with higher-order bias, EFT counterterms and stochastic contributions.

\subsection{Results}\label{sec: results}

We first validated our pipeline by reproducing the preference for a time-dependent DE EoS in the $w_0 w_a$CDM model, using CMB, BAO, SN, lensing and FS datasets. Defining $\Delta \chi^2 \equiv \chi^2_{\rm model} - \chi^2_{\Lambda {\rm CDM}}$, we obtained $\Delta \chi^2 = -13.41$ for the CMB+BAO+SN+lensing combination and $-14.85$ after adding FS power spectrum multipoles information. Considering the two additional parameters of CPL, these correspond to approximate Gaussian-equivalent significances of $3.2\sigma$ and $3.4\sigma$ respectively, in agreement with previous analyses \cite{DES:2025sig, Chudaykin:2025aux, Chudaykin:2025lww}.

\begin{figure}[htbp]
    \centering
    \begin{minipage}[t]{0.48\textwidth}
        \centering
        \includegraphics[width=\linewidth]{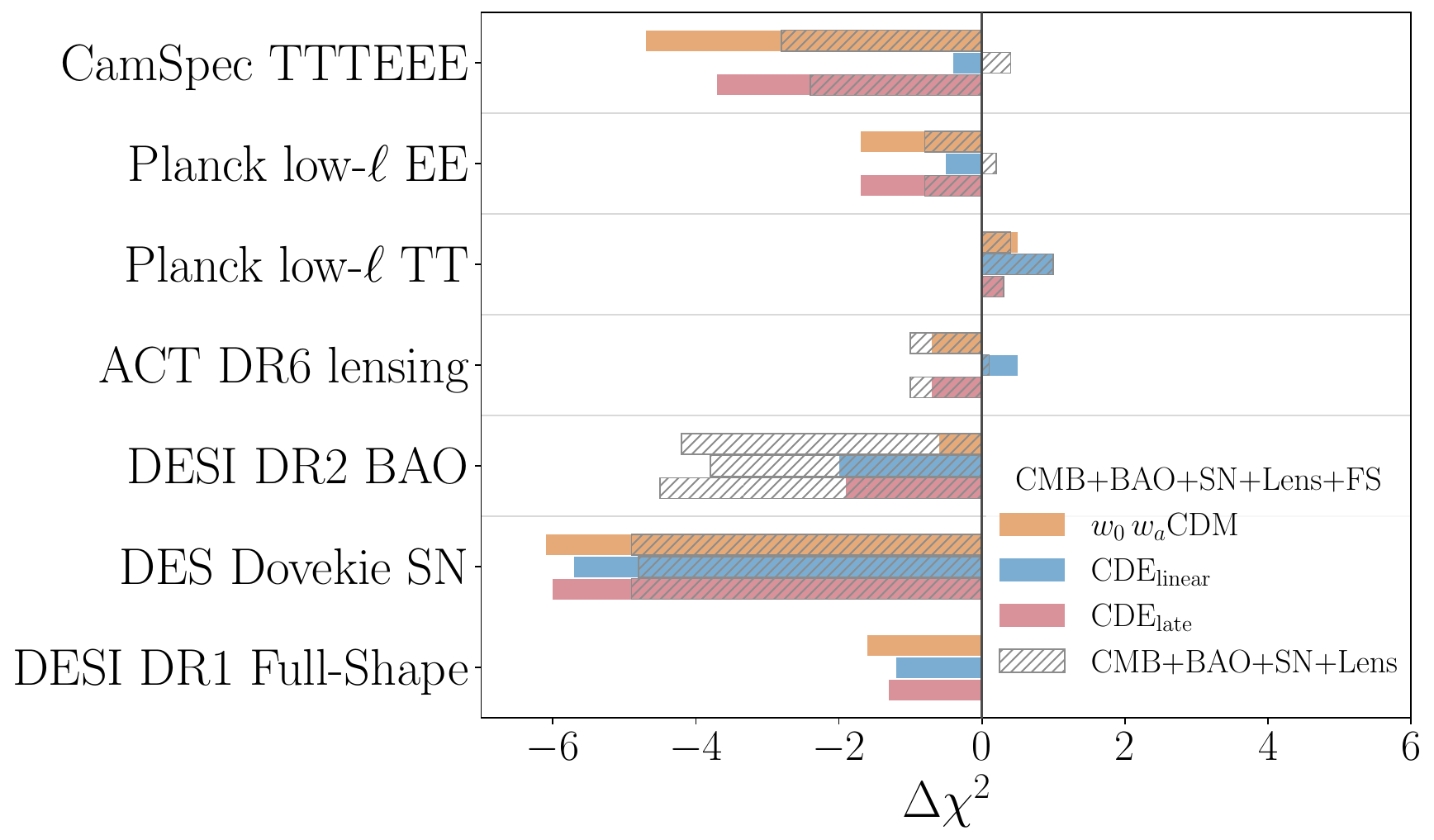}
    \end{minipage}
    \hfill
    \begin{minipage}[t]{0.48\textwidth}
        \centering
        \includegraphics[width=\linewidth]{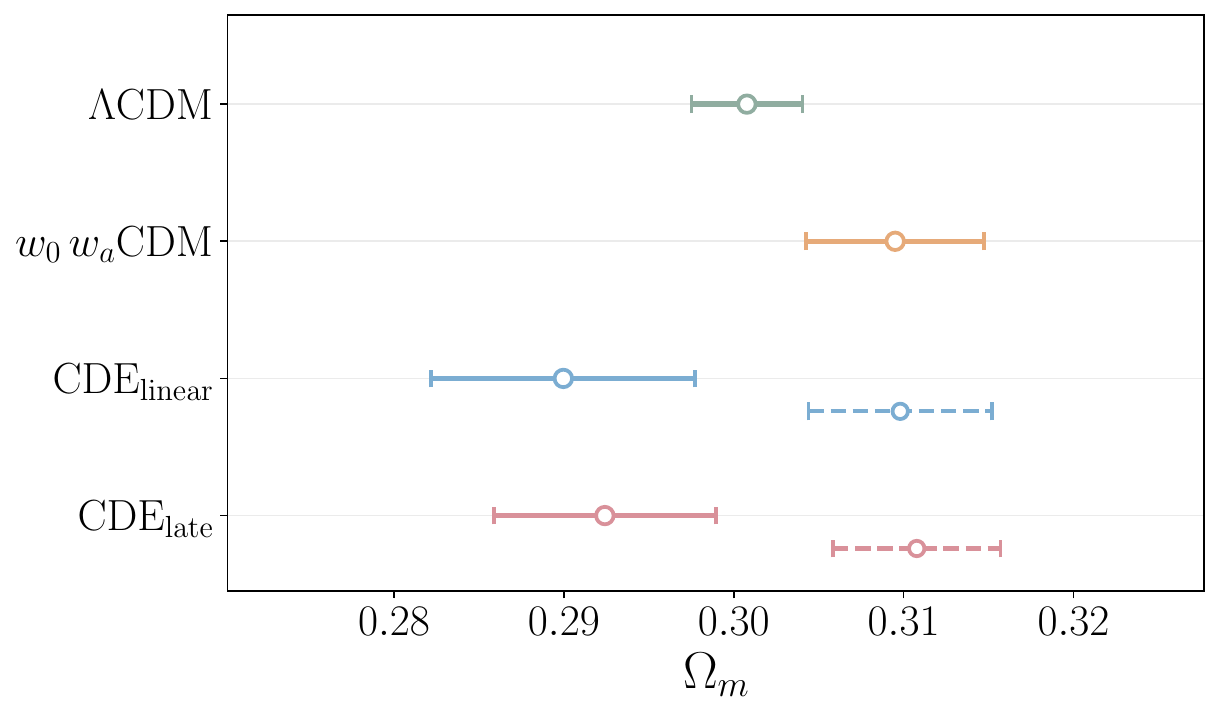}
    \end{minipage}
    \caption{Individual likelihood contributions to
    $\Delta\chi^2 \equiv \chi^2_{\rm model} - \chi^2_{\Lambda{\rm CDM}}$
    with and without FS data (left panel).
    Marginalized constraints on the present-day matter abundance
    $\Omega_m$ for the CMB+BAO+SN+Lens+FS dataset (right panel).
    Dashed lines indicate the corresponding effective matter
    abundance $\Omega_{\rm DM} + \Omega_b$ for the CDE models.}
    \label{fig: delta chi2 and omega_m}
\end{figure}

The two interacting models considered in this work exhibit a different dependence on the time profile of the DM mass. The linear parametrization, represented by CDE$_{\rm linear}$, yields $\Delta \chi^2 = -6.84$ ($-8.33$ including FS), whereas the late transition model, CDE$_{\rm late}$, reaches $\Delta \chi^2 = -13.33$ ($-14.86$ with FS). Thus, within statistical  noise effects, the CDE$_{\rm late}$ parametrization is as favored as $w_0w_a$CDM, corresponding to a Gaussian-equivalent significance with respect to $\Lambda$CDM of $2.9\sigma$ and $3.1\sigma$ without and with FS data, respectively. These numbers take into account the presence of an additional parameter in the theory, bringing the additional number of parameters with respect to $\Lambda$CDM to three.
The individual likelihood contributions are reported in table \ref{tab: delta chi2} and illustrated in the left panel of figure \ref{fig: delta chi2 and omega_m}.


\begin{table*}[htbp]
\centering
\setlength{\tabcolsep}{3pt}
\renewcommand{\arraystretch}{1.2}
\arrayrulecolor{black}

\begin{minipage}[t]{0.485\textwidth}
\centering
\textbf{CMB+BAO+SN+Lens}

\vspace{5pt}
\scriptsize
\begin{adjustbox}{max width=\linewidth}
\begin{tabular}{
    l!{\color{black!20}\vrule}
    r!{\color{black!20}\vrule}
    r!{\color{black!20}\vrule}
    r
}
\hline\hline
\rowcolor{gray!16}
\textbf{Likelihood} & \textbf{CPL} & \textbf{CDE$_{\rm linear}$} & \textbf{CDE$_{\rm late}$} \\
\hline\hline

\arrayrulecolor{black!20}

CamSpec TTTEEE & $-2.8$ & $+0.4$ & $-2.4$ \\
\hline
\textit{Planck} low-$\ell$ EE & $-0.8$ & $+0.2$ & $-0.8$ \\
\hline
\textit{Planck} low-$\ell$ TT & $+0.4$ & $+1.0$ & $+0.3$ \\
\hline
\textsc{ACT DR6} lensing & $-1.0$ & $+0.1$ & $-1.0$ \\
\hline
\textsc{DESI DR2} BAO & $-4.2$ & $-3.8$ & $-4.5$ \\
\hline
\textsc{DES-Dovekie} SN & $-4.9$ & $-4.8$ & $-4.9$ \\
\hline
\textsc{DESI} DR1 Full-Shape & --- & --- & --- \\

\arrayrulecolor{black}
\hline
\rowcolor{gray!16}
\textbf{Total} & $\mathbf{-13.41}$ & $\mathbf{-6.84}$ & $\mathbf{-13.33}$ \\
\hline\hline

\end{tabular}
\end{adjustbox}
\end{minipage}
\hfill
\begin{minipage}[t]{0.485\textwidth}
\centering
\textbf{CMB+BAO+SN+Lens+FS}

\vspace{5pt}
\scriptsize
\begin{adjustbox}{max width=\linewidth}
\begin{tabular}{
    l!{\color{black!20}\vrule}
    r!{\color{black!20}\vrule}
    r!{\color{black!20}\vrule}
    r
}
\hline\hline
\rowcolor{gray!16}
\textbf{Likelihood} & \textbf{CPL} & \textbf{CDE$_{\rm linear}$} & \textbf{CDE$_{\rm late}$} \\
\hline\hline

\arrayrulecolor{black!20}

CamSpec TTTEEE & $-4.7$ & $-0.4$ & $-3.7$ \\
\hline
\textit{Planck} low-$\ell$ EE & $-1.7$ & $-0.5$ & $-1.7$ \\
\hline
\textit{Planck} low-$\ell$ TT & $+0.5$ & $+1.0$ & $+0.3$ \\
\hline
\textsc{ACT DR6} lensing & $-0.7$ & $+0.5$ & $-0.7$ \\
\hline
\textsc{DESI DR2} BAO & $-0.6$ & $-2.0$ & $-1.9$ \\
\hline
\textsc{DES-Dovekie} SN & $-6.1$ & $-5.7$ & $-6.0$ \\
\hline
\textsc{DESI DR1} Full-Shape & $-1.6$ & $-1.2$ & $-1.3$ \\

\arrayrulecolor{black}
\hline
\rowcolor{gray!16}
\textbf{Total} & $\mathbf{-14.85}$ & $\mathbf{-8.33}$ & $\mathbf{-14.86}$ \\
\hline\hline

\end{tabular}
\end{adjustbox}
\end{minipage}

\caption{$\Delta\chi^2\equiv\chi^2_{\rm model}-\chi^2_{\Lambda{\rm CDM}}$ by likelihood at the best-fit (best of two independent minimizations). The results on the right-hand side additionally include full-shape information from \textsc{DESI DR1}.}
\label{tab: delta chi2}
\end{table*}


\begin{figure}[htbp]
    \centering
    \begin{minipage}[t]{0.48\textwidth}
        \centering
        \includegraphics[width=\linewidth]{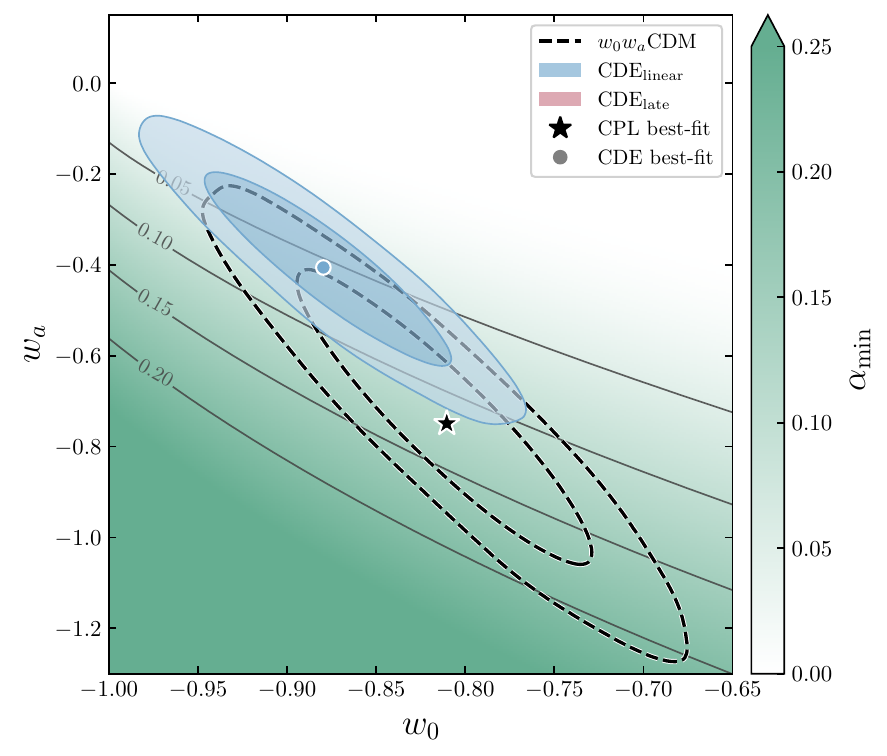}
    \end{minipage}
    \hfill
    \begin{minipage}[t]{0.48\textwidth}
        \centering
        \includegraphics[width=\linewidth]{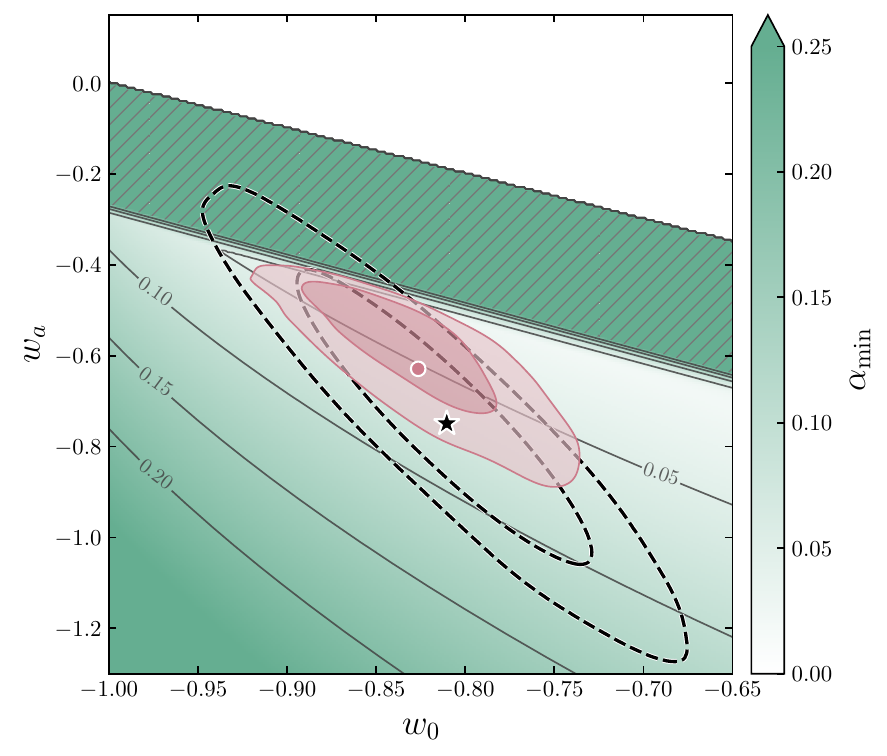}
    \end{minipage}
    \caption{Minimum coupling $\alpha_{\min}$ required to reproduce a given CPL background expansion with a non-phantom scalar field in the $\mathrm{CDE}_{\rm linear}$ (left) and $\mathrm{CDE}_{\rm late}$ (right) models. The colored contours show the 68\% and 95\% marginalized credible regions of the corresponding CDE models, while the black dashed contours refer to $w_0w_a$CDM. Circles and stars indicate the respective best-fit values. For $\mathrm{CDE}_{\rm late}$, the diagonal band corresponding to $-4/3<w_0+w_a<-1$ is forbidden, as in early matter domination the variation of the DM mass is too suppressed to compensate for the effective phantom behavior.}
    \label{fig:accessible w0wa}
\end{figure}

\begin{figure}[htbp]
    \centering
    \begin{minipage}[t]{0.48\textwidth}
        \centering
        \includegraphics[width=\linewidth]{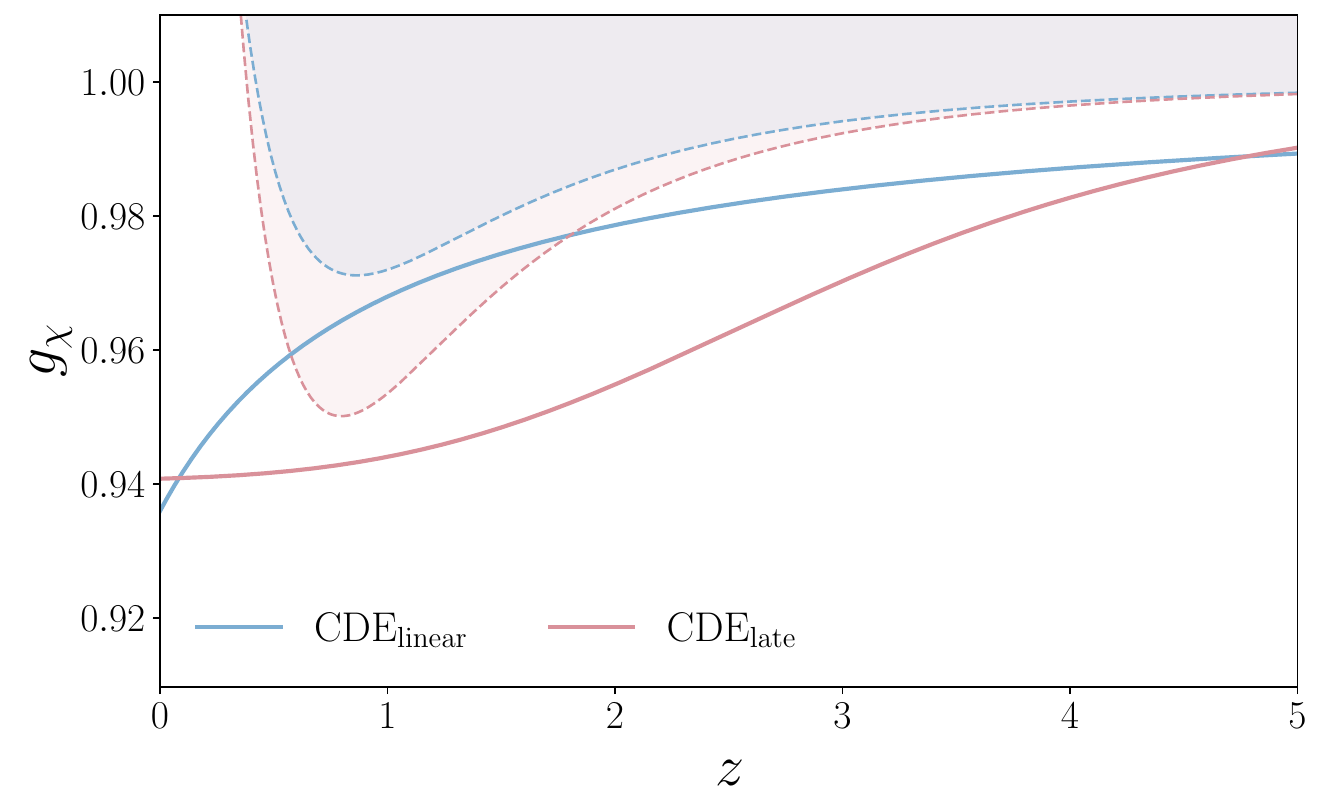}
    \end{minipage}
    \hfill
    \begin{minipage}[t]{0.48\textwidth}
        \centering
        \includegraphics[width=\linewidth]{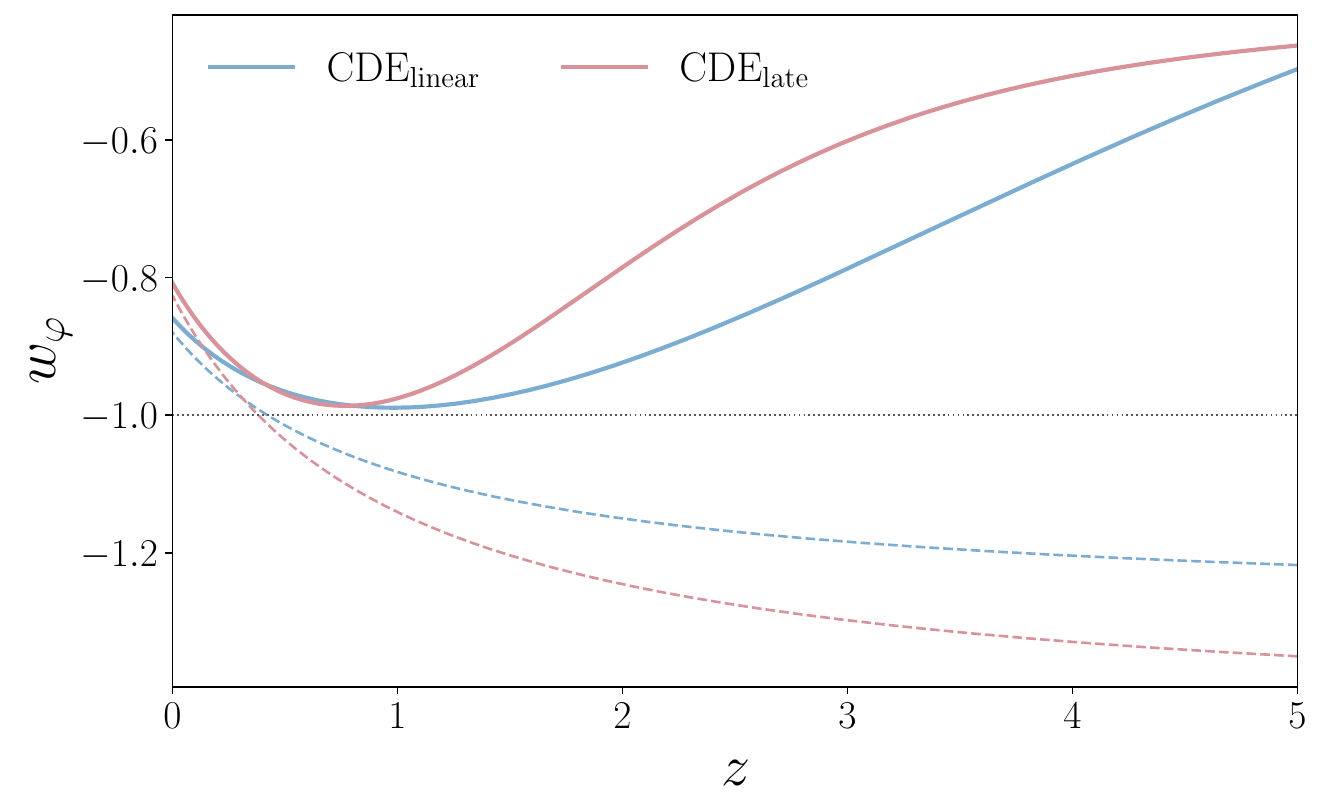}
    \end{minipage}
    \caption{Mass profiles for CDE$_{\rm linear}$ and CDE$_{\rm late}$ (left panel) and EoS (right panel) at the best-fit. The shaded regions in the left panel indicate the values of $g_\DM$ for which the corresponding physical DE EoS violates the condition $w_\DE > -1$. Dashed lines on the right represent the effective EoS that reproduce CPL as if there were no interaction.}
    \label{fig: w and m}
\end{figure}

The hierarchy between the two mass profiles reflects both their ability to reproduce the effective expansion history favored by data while maintaining a physical, non-phantom EoS, and their impact on the evolution of cosmological perturbations.
In our construction $H(z) = H_{w_0w_a{\rm CDM}}(z)$ exactly, whereas the interaction affects perturbative observables through its impact on structure growth. The CDE$_{\rm late}$ model delays the main change of the DM mass until relatively late times, allowing a small integrated transfer at early times and an effective CPL history close to the original best-fit of the $w_0w_a$CDM model as depicted in figure \ref{fig:accessible w0wa}. As shown in table \ref{tab:posterior_constraints}, when including FS, the marginalized effective parameters $(w_0, w_a)$ are given by $(-0.83\pm 0.04, -0.59 \pm 0.10)$ for the CDE$_{\rm late}$ model, compared with $(-0.81\pm0.05,-0.74\pm 0.21)$ for CPL. The CDE$_{\rm linear}$ model instead prefers $(-0.88\pm0.04, -0.40\pm 0.14)$ and thus a substantially less negative $w_a$ which shifts the model towards $\Lambda$CDM. This shift reflects the tension between reproducing the CPL best-fit with a small energy transfer compatibly with $w_\DE>-1$. The physical and effective EoS, together with the associated mass profile, are shown in figure \ref{fig: w and m}.

An important consequence is the distinction between the effective matter density governing the matched expansion history and the physical matter abundance today expressed through equation \eqref{eq: physical DM abundance vs effective}. Since baryons are uncoupled, the physical matter fraction today is
\begin{equation}\label{eq: physical matter abundace vs effective}
    \Omega_m = \Omega_\DM + \Omega_b = \Omega_{\rm DM} g_\DM (1)+ \Omega_b \, ,
\end{equation}

where we have neglected massive neutrinos for simplicity.
The difference from the effective matter abundance $\Omega_{\rm DM} + \Omega_b$ is directly controlled by the mass decrease. A relatively high effective matter fraction, of the kind preferred by CPL fits, can therefore coexist with a lower physical abundance in CDE as shown in the right panel of figure \ref{fig: delta chi2 and omega_m}. This distinction is essential when interpreting the matter density constraints and their correlations with the coupling parameter $\alpha$.


\paragraph{Geometrical Probes and the CMB}

At fixed $H(z)$ and sound horizon $r_d$, BAO and SN data cannot distinguish an interacting CDE realization from its effective CPL background. Their different best-fit contributions in table \ref{tab: delta chi2} therefore arise from the different regions of the effective CPL parameter space accessible to each CDE mass profile, rather than from direct sensitivity of these probes to the interaction.

SN constrain the relative luminosity distance relation, while BAO determine combinations of $D_M(z)/r_d$, $D_H(z)/r_d$ and $D_V(z)/r_d$. With the absolute magnitude marginalized over, SN alone do not provide an absolute determination of $H_0$ \cite{DESI:2025zgx, DES:2025sig, Kim:2003mq}. The primary CMB supplies complementary constraints on the physical densities and the angular acoustic scale $\theta_* = r_s (z_*)/D_M (z_*)$, helping to break the degeneracies of the late-time distance measurements \cite{Planck:2018vyg}.

Because the mass is normalized to its early-time value, $g_\DM(0) = 1$, the matter abundance relevant for pre-recombination acoustic physics is controlled predominantly by the effective DM density, not by the reduced physical abundance at $z=0$. Allowing CPL-like evolution, and also dynamical DE in general, changes the distance to last scattering and the primary CMB then correlates the effective matter abundance, $H_0$ and other parameters in order to preserve the observed acoustic pattern. It is then the combination of CMB, BAO and SN that in the end tends to increase the effective matter fraction today in both the CDE models. 

In the CDE$_{\rm late}$ model this effect is what mainly drives the agreement with high-$\ell$ CMB temperature and polarization spectra, while the same effect is strongly suppressed in the CDE$_{\rm linear}$ case. The reason for this discrepancy, on top of the reason previously discussed, comes also from secondary CMB effects. Interacting CDE models are indeed distinguishable from the matched CPL background through lensing and ISW effects \cite{LaPenna:2026avs}. The ISW contribution depends on the time derivative of the Weyl potential and CMB lensing probes its line-of-sight fluctuations \cite{Sachs:1967er, Lewis:2006fu, Planck:2018lbu}. In the matter era and sub-horizon limit, the linear mass profile gives a suppressed gravitational potential of, see appendix \ref{app: analytic derivations} for details,
\begin{equation}\label{eq: linear phi}
\begin{aligned}
    \Phi &\approx   \Phi^{\rm eff} \Big[ 1 - \frac{6}{7} \frac{\Omega_{\rm DM}}{\Omega_{\rm DM} + \Omega_b}\alpha a \Big] + \mathcal{O}(a^2)\, , \\
   \delta_m &\approx   \delta_m^{\rm eff} \Big[ 1 + \frac{1}{7} \frac{\Omega_{\rm DM}}{\Omega_{\rm DM} + \Omega_b}\alpha a \Big] + \mathcal{O}(a^2)\, ,  
\end{aligned}
\end{equation}
where superscripts ``eff" refer to the effective solution of decoupled scenario.
The above relations imply a suppression of the gravitational potential at fixed expansion history. Moreover the density contrast is larger than in the decoupled scenario in a correlated fashion as also studied in reference \cite{Costa:2025kwt}. These are the key modifications compared to the decoupled scenario. 


\begin{figure}[htbp]
    \centering
    \begin{minipage}[t]{0.48\textwidth}
        \centering
        \includegraphics[width=\linewidth]{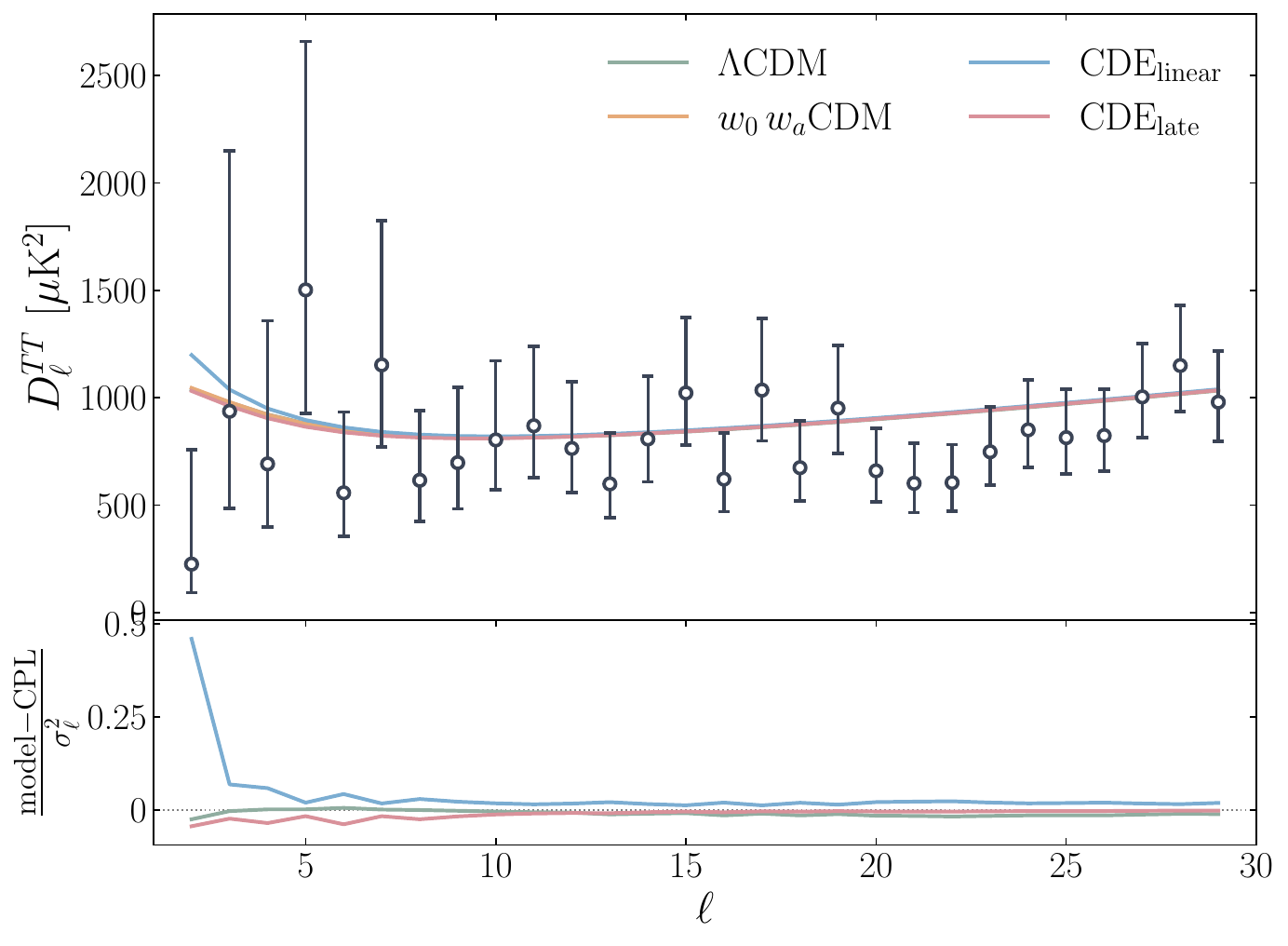}
    \end{minipage}
    \hfill
    \begin{minipage}[t]{0.48\textwidth}
        \centering
        \includegraphics[width=\linewidth]{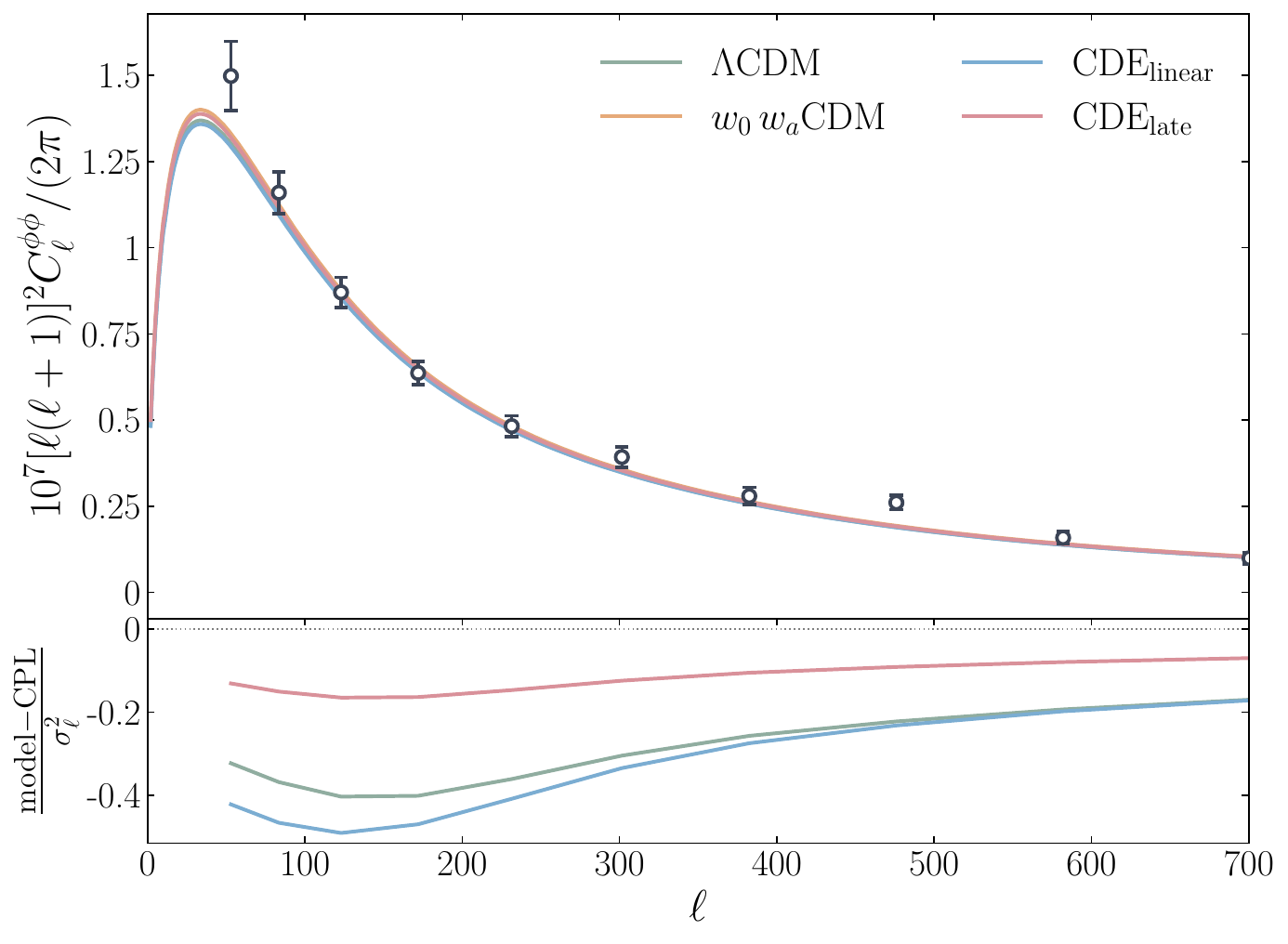}
    \end{minipage}
    \caption{Low-$\ell$ CMB temperature power spectrum (left panel) and lensing potential angular power spectrum (right panel) at the best-fit. Data points are taken from \textit{Planck} \textsc{Commander} and \textsc{ACT DR6} respectively.}
    \label{fig: CMB spectra}
\end{figure}

The more extended evolution of the linear mass profile can therefore accumulate larger departures than a transition delayed to low redshift. This expectation is compatible with the differences illustrated in figure \ref{fig: CMB spectra} and with the less favorable \textsc{ACT} lensing contribution of CDE$_{\rm linear}$.
In addition, the CDE$_{\rm linear}$ scenario predicts an enhanced low-$\ell$ TT power, particularly at the quadrupole $\ell = 2$, consistent with a larger ISW contribution. This enhancement is reduced in the CDE$_{\rm late}$ parametrization. It is worth noting that, once the standard CPL description crosses above the phantom divide for $z\lesssim 0.5$, the mass could then grow entering a regime where the energy exchange is reversed. Such a reversal of the energy transfer could modify the late-time evolution of the gravitational potential and potentially mitigate the ISW contribution. Such a situation is realized in \cite{Khoury:2026svx, Bedroya:2025fwh}.

\paragraph{Full-Shape and Structure Growth}

Although the inclusion of FS data changes the total preference for CDE models by only $(\Delta \chi^2)_{+{\rm FS}} - \Delta \chi^2 \simeq -1.5$, this does not mean that the clustering data contain little information about the interacting sector. BAO constrain mostly the background distance-redshift relation, whereas the broadband galaxy power spectrum shape, Alcock--Paczynski distortions and redshift-space anisotropies also probe the matter content and its growth history \cite{Ivanov:2019pdj, DESI:2024hhd}. Schematically, in the absence of additional relative velocity biases as discussed in appendix \ref{app: FS}, the linear redshift-space contribution is expressed through the Kaiser formula \cite{Kaiser:1987qv}
\begin{equation}\label{eq: RS P_g lin}
    P_g^{s,{\rm lin}}(k,\mu,z) = \Big[ b_1(z) + f(z) \mu^2 \Big]^2 P_m^{\rm lin}(k,z)\, ,
\end{equation}
with $\mu=\hat k \cdot \hat n$ being the cosine of the angle between comoving wave vector $\v{k}$ and the line-of-sight direction $\hat n$, while $b_1(z)$ is the linear galaxy density bias.
The growth rate $f$ includes the interaction contribution being defined as
\begin{equation}\label{eq: growth rate def}
    f(a)= \frac{1}{2} \frac{d \ln P_m^{\rm lin}(k,a)}{d \ln a}\, ,
\end{equation}
where the scale dependence is averaged.
This is not strictly required as for the scale of interest the solution is independent of $k$. 
Rigorously, the transformation in redshift space would require the growth rate appearing in eq. \eqref{eq: RS P_g lin} to be derived from the peculiar velocity of galaxies, which would require the r.h.s. of eq. \eqref{eq: growth rate def} to be replaced by $-\theta_m/(\cH \delta_m)$, allowing for velocity bias. We have explicitly checked that the two definitions agree. Furthermore, as discussed in appendix \ref{app: FS}, allowing for an additional velocity bias at the linear level does not significantly change the best-fit, improving it by $\Delta \chi^2\sim -0.1$.


The modifications of the matter power spectrum are very well approximated by a scale-independent multiplicative correction (see appendix \ref{app: analytic derivations}). In the absence of RSD, such enhancement could largely be absorbed into a redefinition of $b_1$. Thanks to RSD, FS data are then able to constrain the interaction. In practice, both CDE models have comparable FS contributions to $\chi^2$.

\begin{figure}[htbp]
    \centering
    \begin{minipage}[t]{0.48\textwidth}
        \centering
        \includegraphics[width=\linewidth]{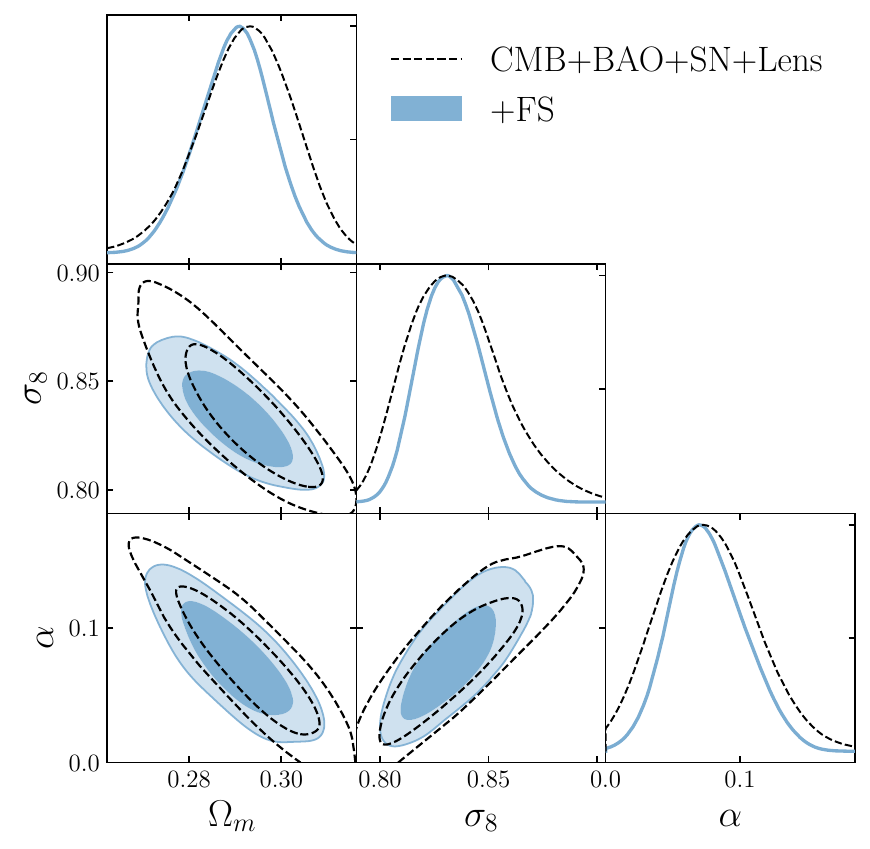}
    \end{minipage}
    \hfill
    \begin{minipage}[t]{0.48\textwidth}
        \centering
        \includegraphics[width=\linewidth]{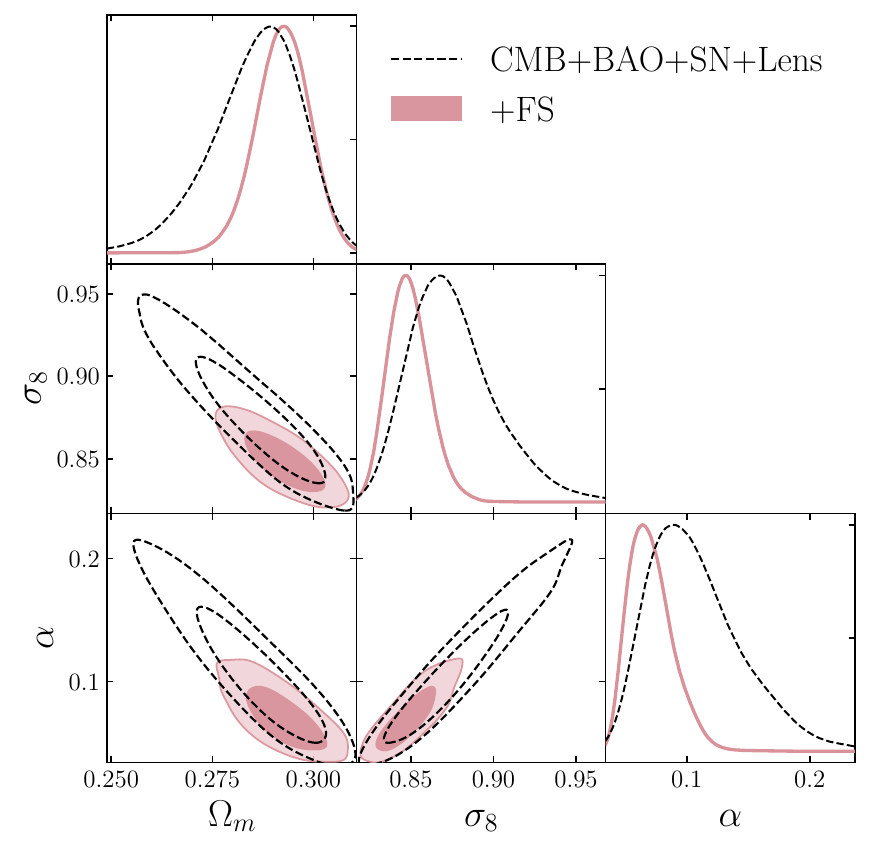}
    \end{minipage}
    \caption{Impact of FS data on the marginalized 1D and 2D posterior
    distributions of the CDE$_{\rm linear}$ (left panel)
    and CDE$_{\rm late}$ (right panel) models.
    Contours show the constraints obtained with the
    CMB+BAO+SN+Lens dataset and with the addition of FS data.}
    \label{fig: corner reduced}
\end{figure}

The effect on the posterior constraints is on the other hand substantial, especially for the CDE$_{\rm late}$ model. From table \ref{tab:posterior_constraints}, adding FS changes $\Omega_m=0.286\pm0.011$ to $0.292\pm0.007$, $\sigma_8=0.875\pm0.026$ to $0.849\pm0.012$ and $\alpha=0.107\pm 0.039$ to $0.071 \pm 0.018$. The corresponding $68\%$ half-widths shrink by about $36\%$, $54\%$ and $54\%$, respectively. For the CDE$_{\rm linear}$ model the same reductions are more modest, about $20\%$, $32\%$ and $22\%$. Figure \ref{fig: corner reduced} shows that FS preferentially reduces the extent of the correlated $\Omega_m$--$\sigma_8$--$\alpha$ directions. Since a larger $\alpha$ transfers more energy away from DM, it lowers $\Omega_m$ while generally enhancing clustering.

One can also look at the significance of a nonzero coupling $\alpha$ in both models. For $\alpha=0$ DE becomes ordinary quintessence that cannot cross the phantom divide and fits the data only slightly better than $\Lambda$CDM. It follows that the improvement is due to the coupling, which is non-zero at about $3.5\sigma$ ($3.8\sigma$ with FS) for CDE$_{\rm late}$, and $2.5\sigma$ ($2.8\sigma$) for CDE$_{\rm linear}$.


The distinction between constraining power and model preference also appears in the likelihood decomposition. In the CDE$_{\rm late}$ model, the relative BAO contribution changes from $-4.5$ to $-1.9$ when FS is included, whereas the relative high-$\ell$ CMB and SN contributions become more favorable, from $-2.4$ to $-3.7$ and from $-4.9$ to $-6.0$ respectively. Thus FS changes the preferred location in parameter space and redistributes the fit among probes, even when its own best-fit relative contribution is modest. A similar mechanism has been identified in the \textsc{DESI DR1} reanalysis of reference \cite{Chudaykin:2025lww}, where FS provides an additional constraint on the matter density and breaks degeneracies with CPL parameters.

\begin{figure}
    \centering
    \includegraphics[width=0.9\linewidth]{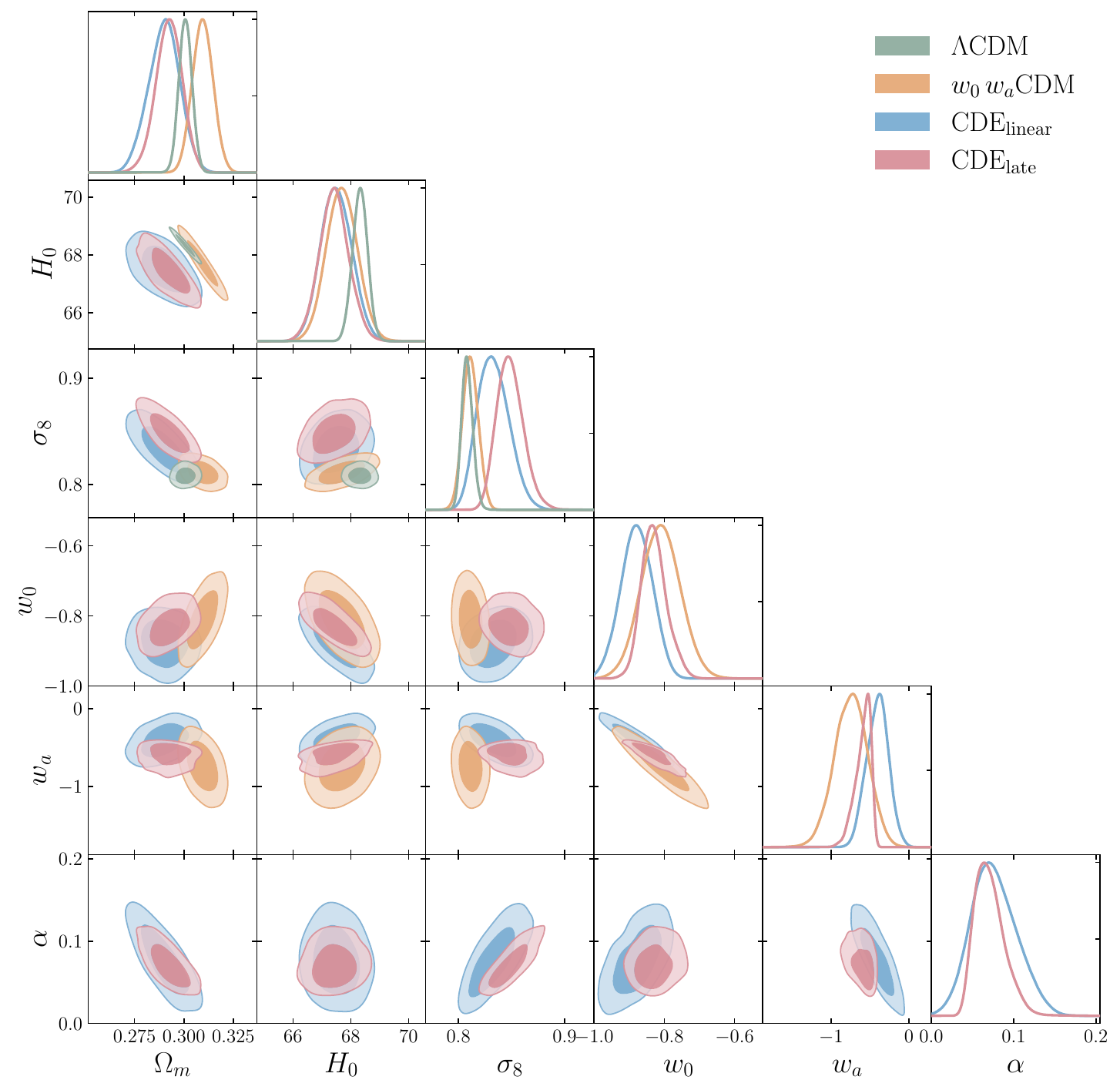}
    \caption{Marginalized 1D and 2D posterior distributions for the
    considered cosmological models obtained with the
    CMB+BAO+SN+Lens+FS dataset.
    Here, $\Omega_m$ denotes the physical matter abundance
    at the present epoch, rather than its effective CPL counterpart.}
    \label{fig: contour Baseline+FS}
\end{figure}

We conclude this section summarizing our results. The preferred CDE realization that exactly reproduces a CPL-like background history is the one whose energy exchange is more suppressed at early times compatible with the requirement of avoiding phantom pathologies in the DE sector. The CDE$_{\rm late}$ model achieves essentially the same goodness of fit as $w_0 w_a$CDM, while the linear profile is disfavored relative to the former being affected by changes accumulated during matter domination. The FS data do not independently create the preference for an energy transfer between dark components, but rather they sharpen the physical interpretation by reducing degeneracies among the present-day matter abundance, the clustering amplitude and the amount of energy transfer. Figure \ref{fig: contour Baseline+FS} shows the marginalized 2D and 1D posterior distributions for the relevant parameters when FS is included.

\paragraph{Other Constraints}

On our bestfits the DM energy density today is about 6\% smaller than in $\Lambda$CDM so one might wonder whether other constraints exist. Ref. \cite{Desmond:2026lds} found that recent galactic-warp measurements constrain an unscreened, long-range force acting only on DM to $\Delta G/G_N<1.7\times10^{-3}$. Since the galaxies lie at $z\lesssim0.05$, this bound probes the interaction near the present epoch, and must therefore be assessed separately for each coupling history. The fifth force coupling is given by $\beta=M_{p} \partial \ln m_\DM/\partial \varphi$ so that $\Delta G/G_N=2\beta^2$. We have checked that the bound is well satisfied in CDE$_{\rm late}$ because the mass is roughly constant while CDE$_{\rm linear}$ would be disfavored.


\begin{table*}[htbp]
    \centering
    \footnotesize
    \setlength{\tabcolsep}{5pt}
    \renewcommand{\arraystretch}{1.25}
    \resizebox{\textwidth}{!}{%
    \begin{tabular}{
        l!{\color{black!20}\vrule}
        c!{\color{black!20}\vrule}
        c!{\color{black!20}\vrule}
        c!{\color{black!20}\vrule}
        c!{\color{black!20}\vrule}
        c!{\color{black!20}\vrule}
        c
        }
        \hline\hline
        \rowcolor{gray!16}
        Dataset
        & $\Omega_m$
        & $H_0$
        & $\sigma_8$
        & $w_0$
        & $w_a$
        & $\alpha$ \\
        \hline\hline


        \multicolumn{7}{c}{\textbf{$\boldsymbol{\Lambda}$CDM}} \\[3pt]

        CMB+BAO+SN+Lens
        & $0.304\pm0.004$
        & $68.1\pm0.3$
        & $0.808\pm0.005$
        & ---
        & ---
        & --- \\

        & $(0.304)$
        & $(68.1)$
        & $(0.807)$
        &
        &
        & \\

        & {\scriptsize $[0.297,\,0.311]$}
        & {\scriptsize $[67.5,\,68.6]$}
        & {\scriptsize $[0.798,\,0.819]$}
        &
        &
        & \\[4pt]

        \arrayrulecolor{black!20}
        \hline
        \arrayrulecolor{black}

        +FS
        & $0.301\pm0.003$
        & $68.3\pm0.3$
        & $0.808\pm0.005$
        & ---
        & ---
        & --- \\

        & $(0.301)$
        & $(68.3)$
        & $(0.808)$
        &
        &
        & \\

        & {\scriptsize $[0.294,\,0.307]$}
        & {\scriptsize $[67.8,\,68.8]$}
        & {\scriptsize $[0.799,\,0.819]$}
        &
        &
        & \\[3pt]

        \hline


        \multicolumn{7}{c}{\textbf{$\boldsymbol{w_0w_a}$CDM}} \\[3pt]

        CMB+BAO+SN+Lens
        & $0.313\pm0.005$
        & $67.3\pm0.5$
        & $0.810\pm0.008$
        & $-0.81\pm0.05$
        & $-0.73\pm0.22$
        & --- \\

        & $(0.314)$
        & $(67.3)$
        & $(0.809)$
        & $(-0.81)$
        & $(-0.70)$
        & \\

        & {\scriptsize $[0.303,\,0.324]$}
        & {\scriptsize $[66.2,\,68.4]$}
        & {\scriptsize $[0.794,\,0.826]$}
        & {\scriptsize $[-0.91,\,-0.70]$}
        & {\scriptsize $[-1.18,\,-0.33]$}
        & \\[4pt]

        \arrayrulecolor{black!20}
        \hline
        \arrayrulecolor{black}

        +FS
        & $0.310\pm0.005$
        & $67.7\pm0.5$
        & $0.811\pm0.007$
        & $-0.81\pm0.05$
        & $-0.74\pm0.21$
        & --- \\

        & $(0.310)$
        & $(67.7)$
        & $(0.812)$
        & $(-0.81)$
        & $(-0.75)$
        & \\

        & {\scriptsize $[0.299,\,0.320]$}
        & {\scriptsize $[66.7,\,68.7]$}
        & {\scriptsize $[0.797,\,0.826]$}
        & {\scriptsize $[-0.92,\,-0.70]$}
        & {\scriptsize $[-1.17,\,-0.34]$}
        & \\[3pt]

        \hline


        \multicolumn{7}{c}{\textbf{CDE}$\boldsymbol{_{\rm linear}}$} \\[3pt]

        CMB+BAO+SN+Lens
        & $0.292\pm0.010$
        & $67.3\pm0.5$
        & $0.835\pm0.022$
        & $-0.87\pm0.05$
        & $-0.41\pm0.17$
        & $0.077\pm0.036$ \\

        & $(0.295)$
        & $(67.4)$
        & $(0.839)$
        & $(-0.88)$
        & $(-0.42)$
        & $(0.066)$ \\

        & {\scriptsize $[0.272,\,0.311]$}
        & {\scriptsize $[66.2,\,68.3]$}
        & {\scriptsize $[0.798,\,0.884]$}
        & {\scriptsize $[-0.96,\,-0.78]$}
        & {\scriptsize $[-0.76,\,-0.10]$}
        & {\scriptsize $[0.014,\,0.150]$} \\[4pt]

        \arrayrulecolor{black!20}
        \hline
        \arrayrulecolor{black}

        +FS
        & $0.290\pm0.008$
        & $67.5\pm0.5$
        & $0.833\pm0.015$
        & $-0.88\pm0.04$
        & $-0.40\pm0.14$
        & $0.076\pm0.028$ \\

        & $(0.292)$
        & $(67.6)$
        & $(0.838)$
        & $(-0.88)$
        & $(-0.41)$
        & $(0.064)$ \\

        & {\scriptsize $[0.274,\,0.305]$}
        & {\scriptsize $[66.5,\,68.6]$}
        & {\scriptsize $[0.807,\,0.864]$}
        & {\scriptsize $[-0.97,\,-0.79]$}
        & {\scriptsize $[-0.68,\,-0.13]$}
        & {\scriptsize $[0.027,\,0.135]$} \\[3pt]

        \hline


        \multicolumn{7}{c}{\textbf{CDE}$\boldsymbol{_{\rm late}}$} \\[3pt]

        CMB+BAO+SN+Lens
        & $0.286\pm0.011$
        & $67.3\pm0.5$
        & $0.875\pm0.026$
        & $-0.81\pm0.05$
        & $-0.72\pm0.18$
        & $0.107\pm0.039$ \\

       & $(0.299)$
          & $(67.2)$
          & $(0.845)$
          & $(-0.83)$
          & $(-0.62)$
          & $(0.057)$ \\

        & {\scriptsize $[0.261,\,0.305]$}
        & {\scriptsize $[66.3,\,68.3]$}
        & {\scriptsize $[0.833,\,0.937]$}
        & {\scriptsize $[-0.89,\,-0.71]$}
        & {\scriptsize $[-1.12,\,-0.46]$}
        & {\scriptsize $[0.049,\,0.196]$} \\[4pt]

        \arrayrulecolor{black!20}
        \hline
        \arrayrulecolor{black}

        +FS
        & $0.292\pm0.007$
        & $67.4\pm0.5$
        & $0.849\pm0.012$
        & $-0.83\pm0.04$
        & $-0.59\pm0.10$
        & $0.071\pm0.018$ \\

        & $(0.295)$
        & $(67.5)$
        & $(0.847)$
        & $(-0.83)$
        & $(-0.63)$
        & $(0.059)$ \\

        & {\scriptsize $[0.279,\,0.305]$}
        & {\scriptsize $[66.4,\,68.4]$}
        & {\scriptsize $[0.826,\,0.876]$}
        & {\scriptsize $[-0.89,\,-0.75]$}
        & {\scriptsize $[-0.82,\,-0.45]$}
        & {\scriptsize $[0.043,\,0.111]$} \\[3pt]

        \hline\hline
    \end{tabular}%
    }
    \caption{
        Marginalized posterior constraints on cosmological
        parameters for the four considered models, with and
        without the inclusion of FS data.
        For each dataset combination, the first line reports
        the weighted posterior mean and the half-width of the
        central $68\%$ credible interval, the second line
        reports the best-fit value in parentheses, and the
        third line reports the central $95\%$ credible interval.
        $H_0$ is expressed in ${\rm km\,s^{-1}\,Mpc^{-1}}$.
    }
    \label{tab:posterior_constraints}
\end{table*}


\section{Robustness of the Full-Shape Analysis}\label{sec: FS consistency test}

In the previous section we found that adding the \textsc{DESI} full-shape (FS) data changes the preference for the interacting models only slightly, by $\Delta\chi^2\simeq-1.5$. On the other hand, FS data reduce the uncertainties on $\sigma_8$ and on the coupling parameter $\alpha$ by about a factor of two. To understand where this information is mostly coming from we repeated the analysis with two modified versions of the FS data:
\begin{itemize}
    \item \textbf{FS cut:} the same likelihood, but using only large scales where essentially the linear theory is applicable, $k<0.08\,h\,$Mpc$^{-1}$ instead of $k<0.2\,h\,$Mpc$^{-1}$;
    \item \textbf{$\boldsymbol{f\sigma_{s8}}$ only:} the whole galaxy power spectrum is replaced here by the six \textsc{DESI DR1} \textsc{ShapeFit} measurements of the growth rate $f\sigma_{s8}(z)$ \cite{DESI:2024jxi}, treated as independent Gaussian points (Note that $f \sigma_{s8}$ differs from the standard $f \sigma_8$ \footnote{{$\sigma_{s8}$ is the rms linear density fluctuation in spheres of radius    
    $R_s = 8\,h_{\rm fid}^{-1}\,{\rm Mpc}\times r_d/r_d^{\rm fid}$,  as in the \textsc{DESI ShapeFit} 
    analysis~\cite{DESI:2024jxi}. For our best fits the two radii differ by at most about 1.4\%, which
    changes $f\sigma_8$ by about 1\%.}}). In the theory prediction $f\sigma_{s8}$ is computed  from the growth of the actual (interacting) matter fluctuations, so the extra force felt by DM is included.
\end{itemize}
The results are collected in table~\ref{tab: FS tests}.


\begin{figure}[htbp]
    \centering
    \begin{minipage}[t]{0.48\textwidth}
        \centering
        \includegraphics[width=\linewidth]{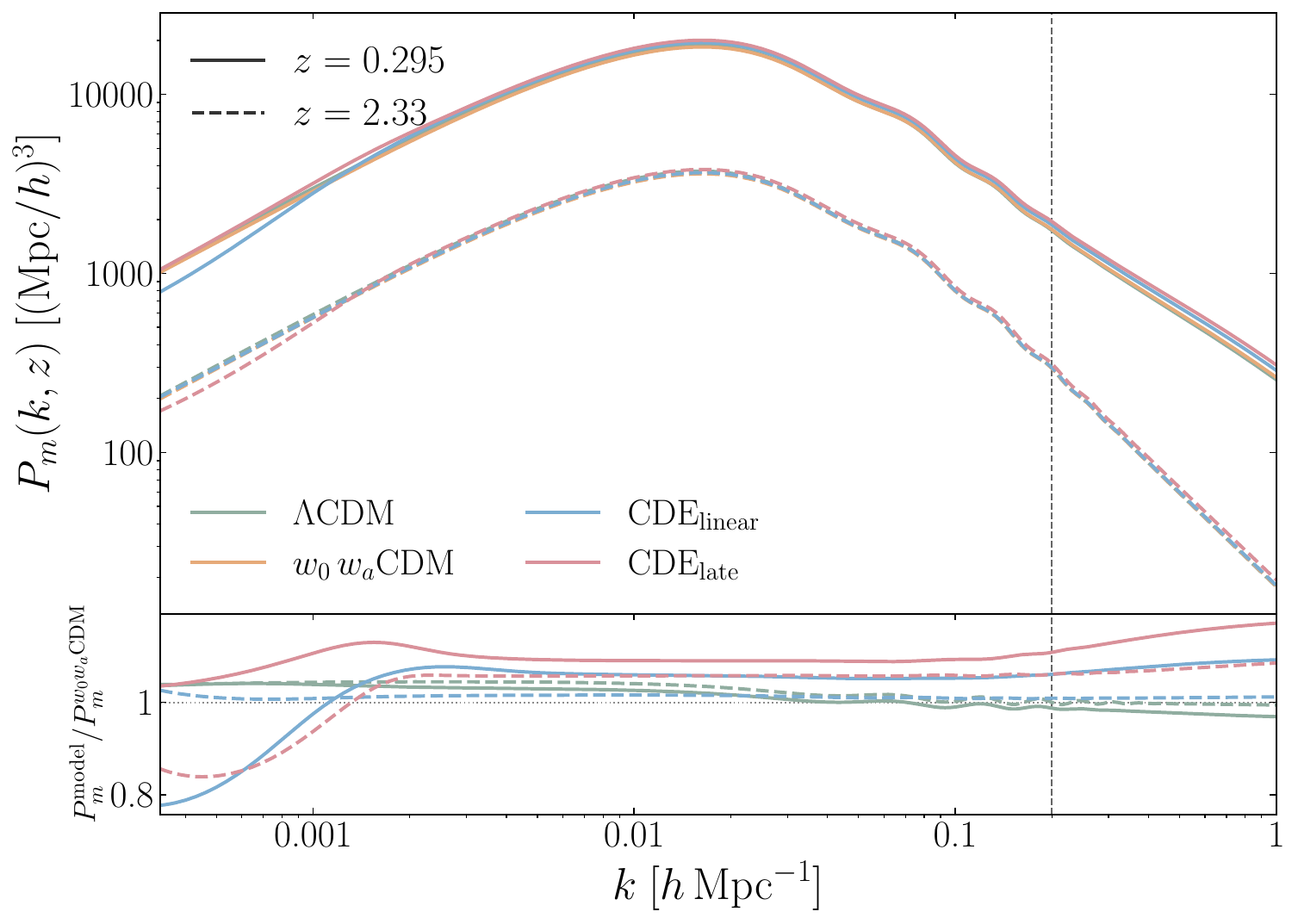}
    \end{minipage}
    \hfill
    \begin{minipage}[t]{0.48\textwidth}
        \centering
        \includegraphics[width=\linewidth]{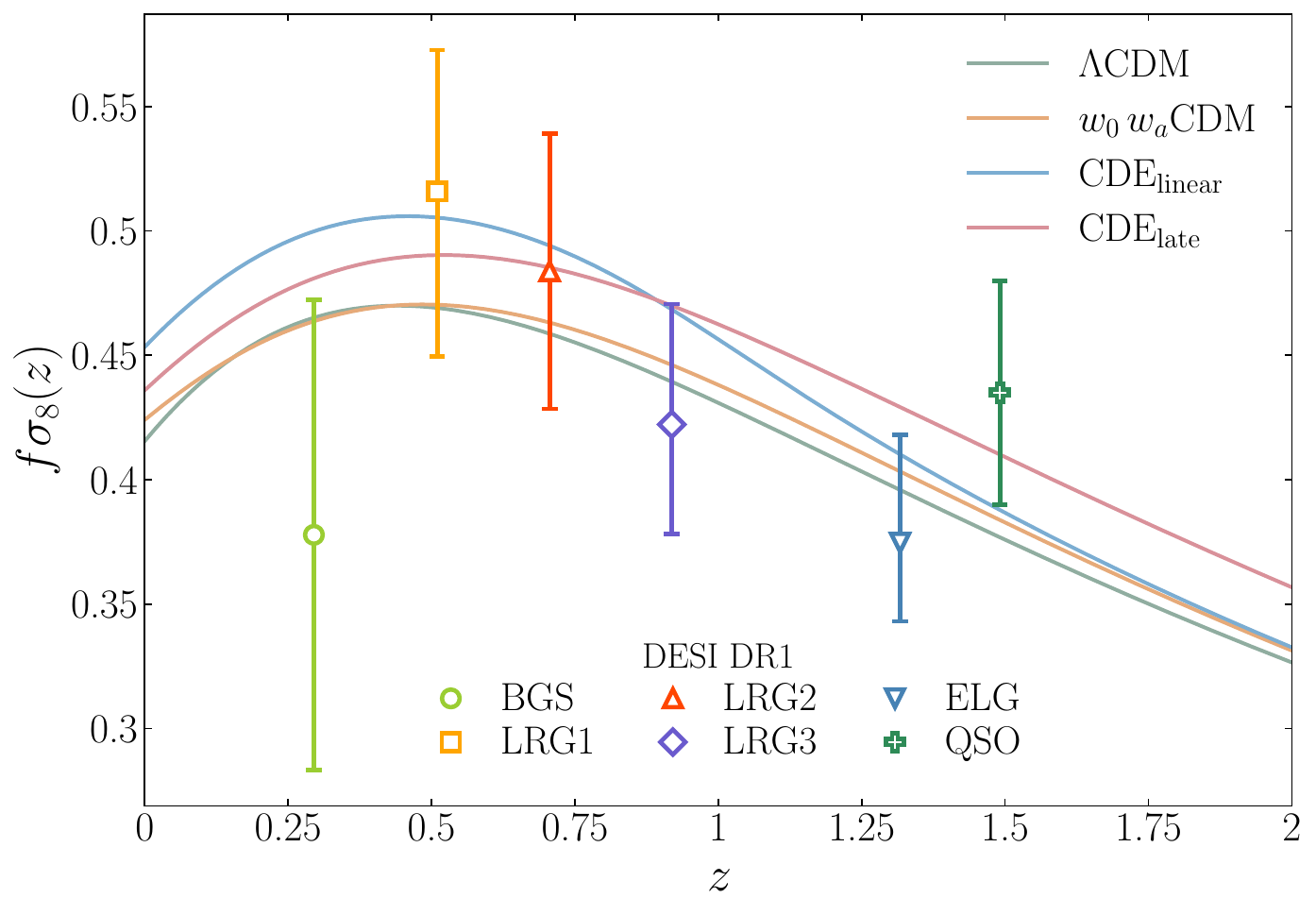}
    \end{minipage}
    \caption{ Total (nonlinear) matter power spectrum (left panel) and growth rate
    $f\sigma_8(z)$ (right panel) for the considered cosmological
    models. The latter is shown for illustrative purposes and
    should be distinguished from $f\sigma_{s8}(z)$, the quantity
    entering the \textsc{ShapeFit} analysis, from which the data points are taken.}
    \label{fig: Pm and Phi}
\end{figure}

\paragraph{Full Scale Range vs Large Scales Only:}

Removing the scales $0.08<k<0.2\,h\,$Mpc$^{-1}$ leaves the relative preference between models essentially unchanged when assessed through the likelihood ratio. Within about one unit of $\chi^2$, all models improve over $\Lambda$CDM by the same amount as with the full scale range (table~\ref{tab: FS tests}).  This indicates that small scales have a marginal impact on the relative quality of the best-fits.

The conclusions from a Bayesian model comparison based on the evidence may, however, be different, given the significant changes in the posterior distributions.
Indeed, with the cut, the CDE$_{\rm late}$ posteriors essentially go back to the ones obtained without any FS data: $\sigma_8=0.877\pm0.024$ and $\alpha=0.111\pm0.035$, to be compared with $0.875\pm0.026$ and $0.107\pm0.039$ without FS, and $0.849\pm0.012$ and $0.071\pm0.018$ with the full range. For $w_0w_a$CDM all three choices instead give the same posteriors. 
One of the reasons is the amount of information: the number of Fourier modes grows like $k^3$, so the region $k<0.08\,h\,$Mpc$^{-1}$ contains only about $6\%$ of the modes in the full analysis.
As also highlighted in reference \cite{Tudes:2026tax}, the constraining power of the FS data on the coupling, whose effects manifest themselves in the growth of structure rather than in the background expansion, therefore comes predominantly from mildly non-linear scales $0.08<k<0.2\,h\,$Mpc$^{-1}$, where a one-loop treatment such as the one used here is necessary.
This motivates checking the EdS approximation adopted in our one-loop analysis. As shown in appendix \ref{app: FS}, including both the standard departures from EdS and the correction induced by the dark sector interaction in the perturbation theory kernels change the $\chi^2$ at the best-fit points by only $-0.06$ and $+0.10$ for CDE$_{\rm linear}$ and CDE$_{\rm late}$ respectively.

\paragraph{Full-Shape vs Growth Rate Only:}

The second test asks to what extent the impact of the current FS data on our models can be captured by growth rate measurements alone.
For this purpose, we used a simplified likelihood based on the $f\sigma_{s8}(z)$ measurements obtained by the \textsc{DESI} collaboration using the so called \textsc{ShapeFit} method. In this test the simplified likelihood is built with the six DESI DR1 ShapeFit measurements of $f\sigma_{s8}(z)$ \cite{DESI:2024jxi}, treated as independent Gaussian data points, neglecting their correlations with the distance and shape parameters measured in the same redshift bins.
With only the six $f\sigma_{s8}$ points the improvement over $\Lambda$CDM is within one unit of $\chi^2$ of the full analysis for all models (table~\ref{tab: FS tests}), and the parameters agree to a fraction of a standard deviation. For CDE$_{\rm late}$ we find $\sigma_8=0.852\pm0.013$ vs $0.849\pm0.012$, $\alpha=0.074\pm0.019$ vs $0.071\pm0.018$ and $w_a=-0.62\pm0.12$ vs $-0.59\pm0.10$; for CPL the parameters agree within $0.1\sigma$, except $H_0$, which differs by $0.7\sigma$. In other words, for these models the impact of full-shape data on the relative quality of the best-fits and in constraining the interaction is largely captured by the growth rate measurements.
This is what one expects: on sub-horizon scales the extra attraction between DM particles enhances the growth of structure by the same factor at all scales, so it simply affects the amplitude of the redshift-space distortions, $f\sigma_8$, but not the shape of the spectrum.


\begin{table}[htbp]
    \centering
    \renewcommand{\arraystretch}{1.3}
    \arrayrulecolor{black}
    \begin{tabular}{
        l!{\color{black!20}\vrule}
        c!{\color{black!20}\vrule}
        c!{\color{black!20}\vrule}
        c!{\color{black!20}\vrule}
        c
    }
        \hline\hline
        \rowcolor{gray!16}
        & no FS & FS ($k\le0.2$ h Mpc$^{-1}$) & FS cut ($k\le0.08$ h Mpc$^{-1}$) & $f\sigma_{s8}$ only \\
        \hline\hline

        \arrayrulecolor{black!20}

        CPL                & $-13.41$ & $-14.85$ & $-14.60$ & $-14.15$ \\
        \hline
        CDE$_{\rm linear}$ & $-6.84$  & $-8.33$  & $-9.20$  & $-7.66$  \\
        \hline
        CDE$_{\rm late}$   & $-13.33$ & $-14.86$ & $-15.99$ & $-13.90$ \\

        \arrayrulecolor{black}
        \hline\hline
    \end{tabular}
    \caption{$\Delta\chi^2\equiv\chi^2_{\rm model}-\chi^2_{\Lambda{\rm CDM}}$
    at the best fit, with CMB+BAO+SN+Lens plus the indicated version
    of the FS data. Each column uses its own $\Lambda$CDM reference.}
    \label{tab: FS tests}
\end{table}

Figure~\ref{fig: Pm and Phi} shows $f\sigma_8(z)$ at the best fit of each model, together with the six \textsc{DESI} points. 
The right panel suggests that the predicted enhanced clustering is qualitatively more compatible with the growth measurements from LRG1, LRG2 and QSO, but less so with BGS, LRG3 and ELG.
The CDE models predict more growth than $\Lambda$CDM: CDE$_{\rm late}$ is $5$--$8\%$ above $\Lambda$CDM for $0.5<z<1.5$ (e.g.\ $f\sigma_8=0.461$ vs $0.426$ at $z=1$), while CDE$_{\rm linear}$ has the largest excess at low redshift ($0.505$ vs $0.465$ at $z=0.5$) and approaches CPL at $z>1$. CPL stays within $2\%$ of $\Lambda$CDM. These differences are smaller than the \textsc{DESI DR1} error bars, which are $10$--$20\%$ per point: the six points give $\chi^2$ between $4.5$ and $5.3$ for all four best fits. Current growth data therefore cannot tell the models apart; what they do is limit how large the coupling can be, as seen above. Adding the FS data moves the best-fit curves only very little (the largest shift is a $1\%$ decrease of CDE$_{\rm linear}$ at low redshift). The more precise growth measurements expected from future \textsc{DESI} releases could be able to reduce error bars from the current precision on $f \sigma_8$ of about $\sim 4.7\%$ \cite{DESI:2024jxi} to approximately $\sim 1.5\%$ over the redshift range $0<z<1.1$ \cite{DESI:2023dwi}. Such an improvement could directly test the $5$--$8\%$ excess predicted by CDE$_{\rm late}$ at $z\sim1$.

\section{Beyond the CPL Reconstruction: a Scalar-Field Realization}\label{sec: tanh}

In the previous section we took the point of view of reproducing a given background, focusing on $w_0w_a$CDM. In the CDE$_{\rm linear}$ and CDE$_{\rm late}$ models we take as input the DM mass as a function of time and one can reconstruct numerically the potential and mass as a function of $\varphi$ so that the expansion history is exactly that of $w_0 w_a$CDM. As shown the model with a sharp late time transition provides a fit comparable to $w_0w_a$CDM.


\begin{figure}[t]
    \centering

    \begin{minipage}[c]{0.32\textwidth}
        \centering
        \includegraphics[width=\linewidth]{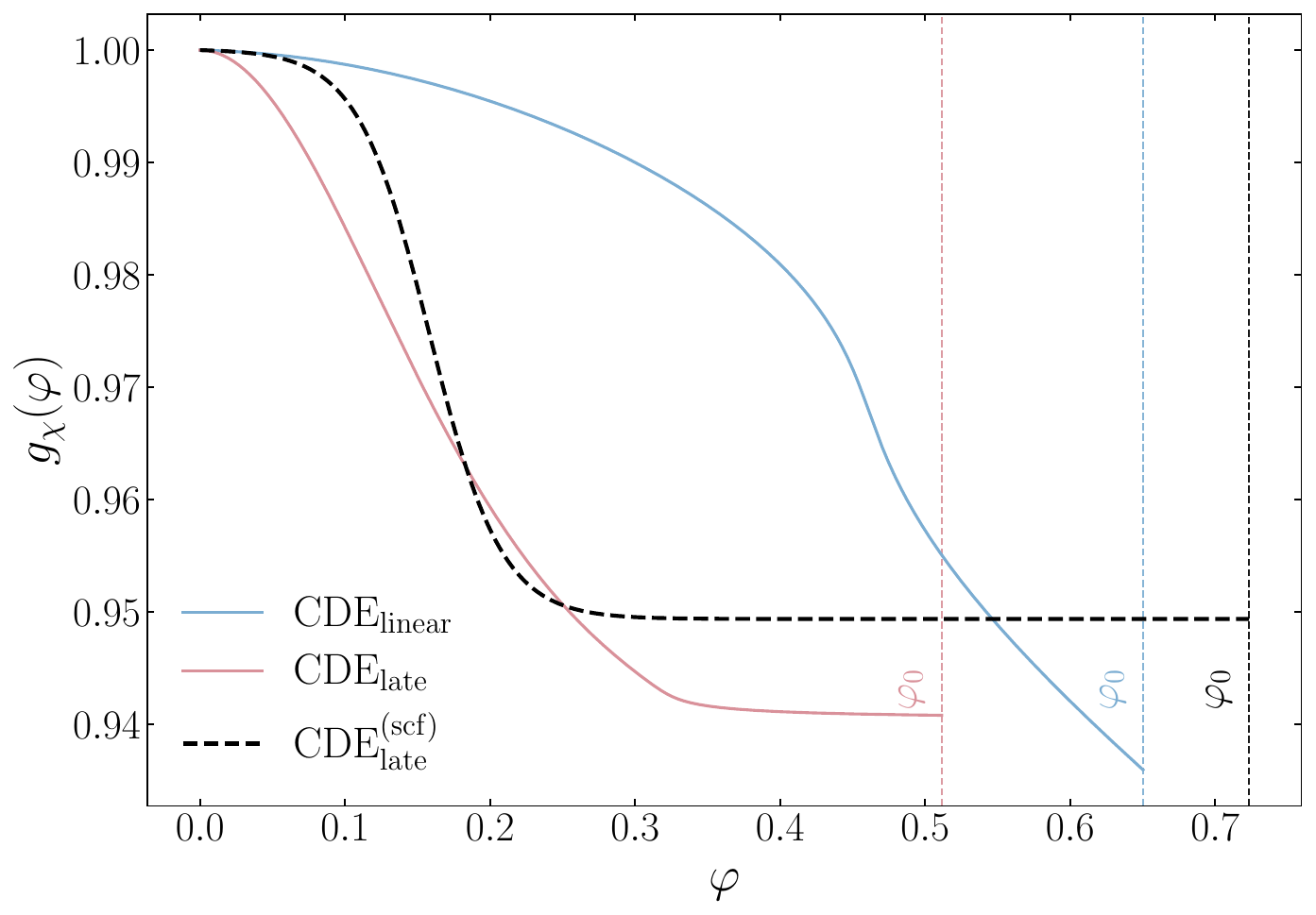}
    \end{minipage}
    \hfill
    \begin{minipage}[c]{0.32\textwidth}
        \centering
        \includegraphics[width=\linewidth]{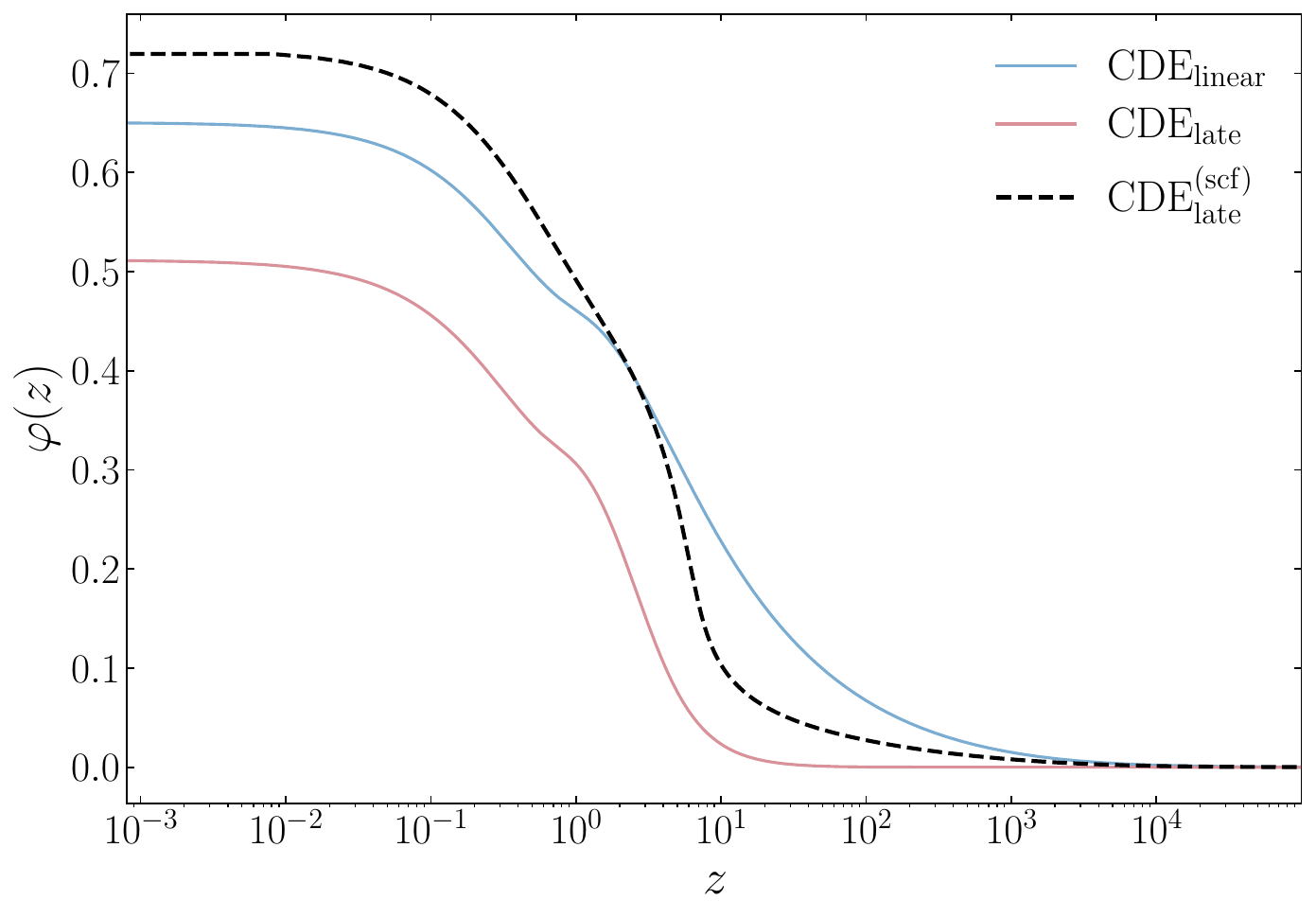}
    \end{minipage}
    \hfill
    \begin{minipage}[c]{0.32\textwidth}
        \centering
        \includegraphics[width=\linewidth]{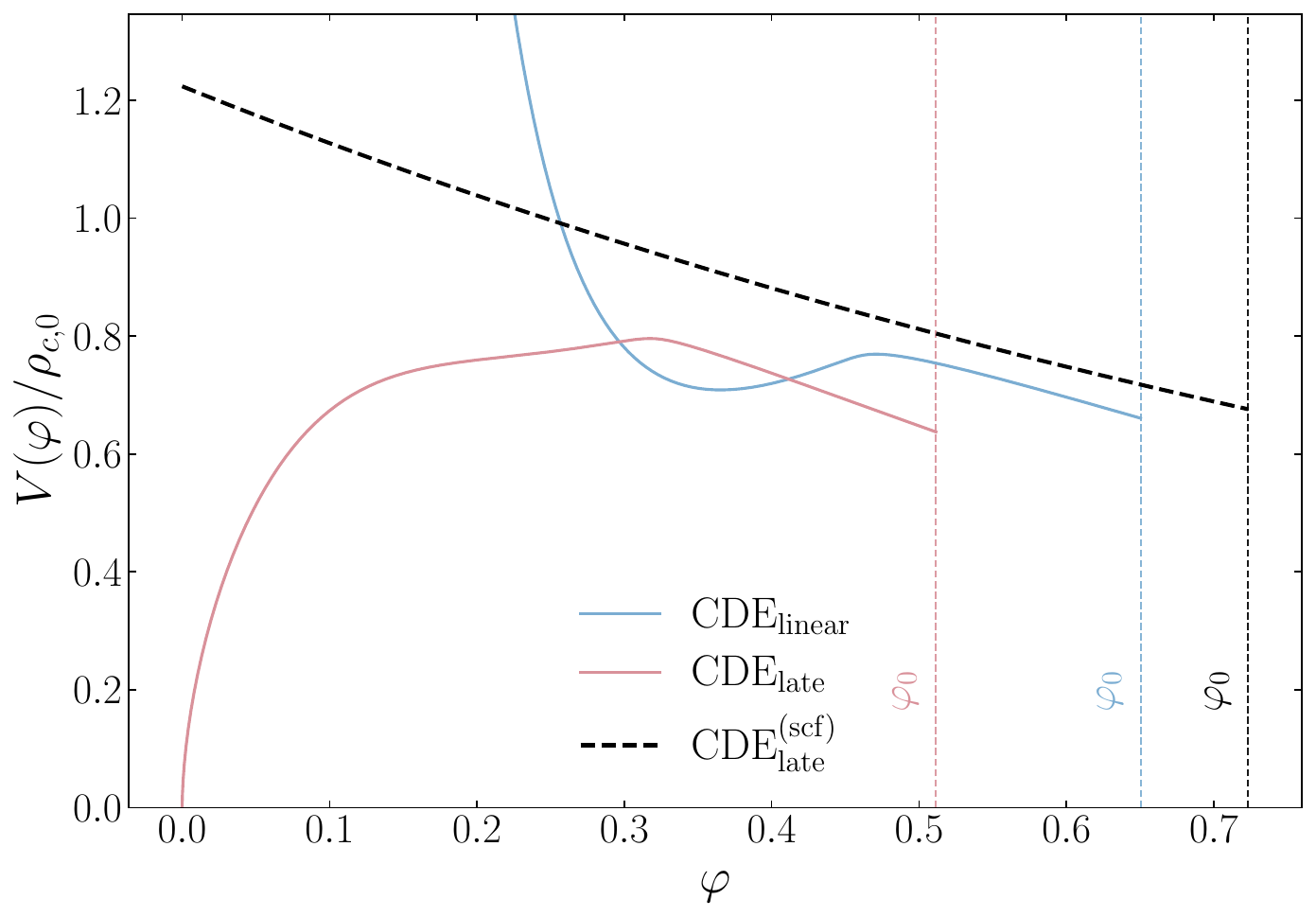}
    \end{minipage}

    \caption{
    Evolution of the field-dependent DM
    mass (left panel), scalar field $\varphi$ as a function
    of the redshift (central panel) and scalar field potential
    (right panel), evaluated at the best-fit values. For the CDE$_{\rm linear}$ and CDE$_{\rm late}$ models all quantities are reconstructed following the procedure presented in \cite{LaPenna:2026avs} and outlined in section \ref{sec: theory}.
    }
    \label{fig:scf_reconstruction}
\end{figure}

It is natural to ask whether a scalar model with a simple potential and mass can produce similar results. Indeed in the fluid approach we insisted on reproducing $w_0w_a$CDM
at all times but this is not necessary when the DE becomes
 negligible. We found that a similar behavior can be easily reproduced. We consider as an example a scalar field with an exponential potential and a DM mass with a smooth step that we name CDE$_{\rm late}^{\rm (scf)}$,
\begin{equation}\label{eq: tanh model}
    V(\DE)=V_0\, e^{-\lambda \DE}\,, \qquad \frac{m_\DM(\DE)}{m_{\DM,\star}} = 1-\frac{\Delta}{2}\left[1+\tanh\frac{\DE-\DE_t}{\sigma_t}\right],
\end{equation}
with $\DE$ in units of the reduced Planck mass. The field obeys
\begin{equation}
    \DE'' + 2\cH\DE' + a^2\, \frac{dV}{d\DE} = -a^2\,\frac{d\ln m_\DM}{d\DE}\,\rho_\DM\,,
\end{equation}
and the DM density follows from \eqref{eq: background conservation DM-DE}. We assume the field to start at rest at $\DE=0$ deep in the radiation era, and $V_0$ is fixed by requiring a flat Universe. Both the potential and the coupling push the field to larger values; when it crosses the step, around $\DE\simeq\DE_t$, the DM mass drops by the fraction $\Delta$, and afterwards it goes to constant. Here the expansion history is {\it not} fixed to CPL, but it follows from the dynamics. The model has four parameters beyond $\Lambda$CDM ($\lambda$, $\Delta$, $\DE_t$, $\sigma_t$), and we assume the following flat priors $\lambda\in[0,3]$, $\Delta\in[0,0.3]$, $\DE_t\in[0,1]$, $\sigma_t\in[0.01,1]$.
The best-fit has $\lambda=0.81$, $\Delta=0.047$, $\DE_t=0.17$, $\sigma_t=0.057$ without FS data, and almost the same values with FS ($\lambda=0.82$, $\Delta=0.051$, $\DE_t=0.16$, $\sigma_t=0.050$). The DM mass therefore drops by about $5\%$, but slightly earlier than in CDE$_{\rm late}$, at $z\approx3$--$8$, after which the interaction is switched off. While the field crosses the step, DM particles feel an additional attractive force mediated by the scalar, which enhances the growth of structure; once the coupling switches off, growth proceeds at a $\Lambda$CDM-like rate, but the amplitude gained is retained: $\sigma_8 = 0.837$ (0.845  with FS), a value between CPL and CDE$_{\rm late}$.

Figure \ref{fig:scf_reconstruction} compares this scalar field model with the reconstructed field, mass and potential of the CDE models of the previous sections. The major difference is visible in the potential, where the approximately linear shape is recovered for sufficiently high field values, but lower values have qualitatively different behaviour. In particular, as outlined in section \ref{sec: theory}, the CDE$_{\rm late}$ model exhibits a potential that goes like $V\sim \sqrt{\varphi}$ during matter domination, while CDE$_{\rm late}^{\rm (scf)}$ has an approximately linear potential at all times. Notice that the field can indeed climb the potential as this is the bare potential without considering the energy injection from DM.

Results of the fit are shown in table \ref{tab:scalar_chi2}. The CDE$_{\rm late}^{\rm (scf)}$ model improves over $\Lambda$CDM by $\Delta\chi^2=-13.9$ without and $-16.8$ with FS data. In absolute terms this is as good as CPL and CDE$_{\rm late}$, and with FS it is even better by about 2. Taking into account the four extra parameters, however, the preference over $\Lambda$CDM is respectively $2.7\sigma$ and $3.1\sigma$  . Given this, the  
  data do not clearly prefer the model over CPL or CDE$_{\rm late}$.

This model shares some of the features presented in \cite{Obied:2026flz}, where instead of a step-like function, an exponential coupling is assumed also for the mass. However our results are qualitatively different. In particular, including FS in our analysis we never find that this improves the $\Delta\chi^2$ as significantly as claimed,\footnote{We have checked that with our simplified $f\sigma_{s8}$ \textsc{DESI} likelihood the model in~\cite{Obied:2026flz} gives $\Delta\chi^2\approx -14$ vs $\Lambda$CDM, i.e. similar to CDE$_{\rm late}$.} although having important impact in constraining power.


\begin{table}[t]
\centering
\small
\setlength{\tabcolsep}{10pt}

\begin{tabular}{lccc}
\hline\hline
\rowcolor{gray!16}
Model & $N_{\mathrm{extra}}$ & no FS & +FS \\
\hline
$w_0w_a$CDM
& 2 & $-13.41\;(3.2\sigma)$ & $-14.85\;(3.4\sigma)$ \\

CDE$_{\mathrm{late}}$
& 3 & $-13.33\;(2.9\sigma)$ & $-14.86\;(3.1\sigma)$ \\

CDE$_{\rm late}^{\rm (scf)}$
& 4 & $-13.90\;(2.7\sigma)$ & $-16.75\;(3.1\sigma)$ \\

\hline\hline
\end{tabular}

\caption{
$\Delta\chi^2\equiv
\chi^2_{\mathrm{model}}-\chi^2_{\Lambda\mathrm{CDM}}$
at the best-fit, with the corresponding approximate
Gaussian-equivalent significance in parentheses.
All fits include CMB+BAO+SN+lensing;
+FS additionally includes \textsc{DESI DR1} full-shape data.
}
\label{tab:scalar_chi2}

\end{table}

\FloatBarrier

\section{Discussion and Outlook}\label{sec: conclusion}

In this work we studied consistent realizations of phantom dark energy -- in particular the $w_0w_a$CDM background expansion -- and compared them with cosmological data including the full-shape matter power spectrum. These scenarios can be simply realized through a coupling between a quintessence scalar field describing DE and a cold DM species whose mass is determined by the evolution of the quintessence field. 
Given the $w_0w_a$CDM background, the DM mass evolution modifies the evolution of perturbations, affecting structure growth and breaking the degeneracy with the effective decoupled model. 

The goal of this  paper was to study how well these consistent scenarios reproduce the success of $w_0w_a$CDM
using the full suite of cosmological data.
We considered two different mass profiles: one evolving linearly with the scale factor and one characterized by an energy transfer localized at late times, similar to a phase transition. Despite the similar reduction of the DM mass for the best-fit parameters, approximately $6\%$, the two models exhibit different levels of agreement with the data. While CDE$_{\rm linear}$ only partially improves $\Lambda$CDM fit, CDE$_{\rm late}$ provides a fit as good as $w_0w_a$CDM. Including FS information, we obtain $\Delta \chi^2= -8.33$ and $-14.86$ for the two CDE parametrizations, respectively, compared to $-14.85$ for $w_0w_a$CDM. For CDE$_{\rm late}$ this corresponds to a preference over $\Lambda$CDM of approximately $3.1\sigma$, accounting for the three additional parameters.

The origin of this difference is twofold. On the one hand, the requirement of avoiding phantom crossing restricts the region $(w_0,w_a)$ of parameter space accessible to each mass parametrization . In particular, CDE$_{\rm linear}$ favors a less negative $w_a$, shifting the effective expansion history towards that of $\Lambda$CDM. On the other hand, a mass variation extending throughout matter domination introduces modifications of the evolution of the gravitational potential that affect CMB secondary anisotropies. Interestingly, most of the deterioration of the fit of CDE$_{\rm linear}$ with respect to $w_0w_a$CDM is associated with CMB and CMB lensing measurements, while the fit to  SN and BAO remains comparable.
The CDE$_{\rm late}$ parametrization instead allows us to simultaneously access the region of the parameter space favored by $w_0w_a$CDM and suppress deviations from the standard evolution of perturbations at early times.

As shown analytically during matter domination, a decreasing DM mass leads to an enhancement of matter density perturbations accompanied by a suppression of the gravitational potential. The latter affects both CMB lensing and the ISW effect, making CMB observations particularly sensitive not only to the total amount of energy transferred between the dark components, but also to the epoch at which this transfer takes place.

The inclusion of FS information does not substantially alter this picture, marginally improving the $\Delta \chi^2$ with respect to $\Lambda$CDM for both CDE models. Its main impact is instead the constraints on the interaction. Including FS, we obtain $\alpha = 0.076\pm 0.028$ and $\alpha = 0.071\pm 0.018$ for CDE$_{\rm linear}$ and CDE$_{\rm late}$, respectively. In particular, for the latter the inclusion of FS reduces the uncertainties on  both $\alpha$ and $\sigma_8$ by approximately a factor of two. Interestingly, while most of this constraining power is lost when restricting the analysis to scales $k\le 0.08$ h Mpc$^{-1}$, it can be largely recovered using only the six \textsc{DESI} measurements of $f \sigma_{s8}(z)$, with inferred cosmological parameters agreeing within a fraction of the standard deviation. This result is somewhat expected given the approximately scale-independent enhancement of the linear matter power spectrum and the small deviation from EdS kernels. The validity of this approximation is further supported by the negligible impact of the interaction-induced corrections to these kernels on the best-fit ($|\Delta \chi^2| \lesssim 0.1$ at the best-fit).

Motivated by the observational success of CDE$_{\rm late}$, we have also explored a model starting directly from a scalar field Lagrangian, rather than requiring an exact reconstruction of the CPL background. A simple exponential potential combined with a smooth step in the field-dependent mass reproduces a similar phenomenology, with a mass reduction of approximately $5\%$ occurring at $z\sim 3$--$8$. The model fits the data slightly better than $w_0w_a$CDM ($\Delta\chi^2=-13.9$, and $-16.8$ with FS, against $-13.4$ and $-14.9$), although at the cost of additional parameters.

From a broader perspective, note also that while we have focused on canonical quintessence, our reconstruction framework could be extended to k-essence models, allowing also to explore clustering properties of DE. A distinctive physical consequence of the interaction, however, remains the violation of the equivalence principle between DM and baryons. While we find that the inclusion of a relative velocity bias has negligible impact on the goodness of fit to current FS data at leading order, upcoming full-shape measurements from \textsc{DESI DR2}, together with observables sensitive to the relative dynamics of the two species, may help establish whether the evidence for evolving DE is revealing new properties of DE itself or of its interaction with DM.

\newpage

\subsubsection*{Acknowledgments}
We wish to thank Diego Redigolo and Marko Simonovi\'c for useful discussions.
We gratefully acknowledge the Galileo Galilei Institute for Theoretical Physics (Florence) for hospitality. MR is supported by the Italian Ministry of University and Research (MUR) via the PRIN 2022 project n. 20228WHTYC (CUP:I53C24002320006). OHEP is supported in part by the National Science Foundation under grant number PHY-2609396.
MMI is supported by the Office of High Energy Physics of U.S. Department of Energy under grant Contract Number DE-SC0012567. Part of the numerical computations were performed on the Nyx cluster at the Institut de Ci\`encies del Cosmos, Universitat de Barcelona (ICCUB).
We acknowledge ISCRA for awarding this project access to the LEONARDO supercomputer, owned by the EuroHPC Joint Undertaking, hosted by CINECA (Italy).
We used the AI assistant Claude (Anthropic) for parts of the coding, data analysis and plotting, and to assist in drafting certain sections of the manuscript; all results and text were checked by the authors.

\appendix

\section{Linear Order Equations}\label{app: analytic derivations}

In this section we provide details concerning the linear order expansion implemented in the CDE model presented. For further details we refer to \cite{Ma:1995ey} for a general treatment of linear order perturbation theory in cosmology and to \cite{Amendola:2003wa, Archidiacono:2022iuu} for a similar derivation. We expand around the homogeneous FLRW metric focusing on scalar modes
\begin{equation}\label{eq: FLRW expansion}
    ds^2 = a^2 \big[ -(1+2\Psi)d\eta^2 + (1-2\Phi) \delta_{ij} dx^i dx^j \big]\, ,
\end{equation}
where $\Psi, \, \Phi$ are the two gravitational potentials in Newtonian gauge. 
In our modified version of \textsc{CLASS-PT} we implemented all equations in Newtonian gauge, using synchronous gauge only to set initial conditions following the standard \textsc{CLASS} procedure.
The non-linear treatment, that might have spurious IR divergencies in the Newtonian gauge, has been checked both on the $\Lambda$CDM and CPL native implementations.
Since we will be interested in late-time solutions, where anisotropic stress can be neglected, we will set $\Psi = \Phi$ in the following.
Starting from equations \eqref{eq: energy-momentum conservation DM-DE} with \eqref{eq: four-vector current} we expand each variable and get the following continuity and Euler equations for DM
\begin{equation}\label{eq: DM continuity euler}
\begin{aligned}
    & \delta'_\DM + \theta_\DM - 3 \Phi' = {\cal M} \Big( \Phi + \frac{\delta_\DE}{1+w_\DE} \Big) + \Big[ {\cal M}' + {\cal M} \Big( 2 \cH + {\cal M} \frac{R_\DM}{1+w_\DE} \Big) \Big] \frac{\theta_\DE}{k^2}\, ,\\
    & \theta'_\DM + \cH \theta_\DM - k^2 \Phi = {\cal M} (\theta_\DE - \theta_\DM)\, ,
\end{aligned}
\end{equation}
where $\theta$ is the spatial divergence of the velocity perturbation and $\delta=\delta\rho/\rho$ is the density contrast. We also denote $R_\DM = \rho_\DM / \rho_\DE$. Analogously, we can derive the continuity and Euler equations for DE
\begin{equation}\label{eq: DE continuity euler}
\begin{aligned}
    & \delta'_\DE + 3 \cH \Big( \frac{\delta p_\DE}{\rho_\DE} - w_\DE \delta_\DE \Big) - 3 (1+w_\DE) \Phi' = - R_\DM {\cal M} \Big( \Phi + \delta_\DM - \frac{w_\DE}{1+w_\DE} \delta_\DE \Big) -\\
    & \hspace{5cm} - \Big[ (1+w_\DE)k^2 + R_\DM \Big( {\cal M}' + {\cal M} \Big( 2 \cH + {\cal M} \frac{R_\DM}{1+w_\DE} \Big) \Big) \Big] \frac{\theta_\DE}{k^2}\, ,\\
    & \theta'_\DE + \Big( \frac{w'_\DE}{1+w_\DE} + \cH (1- 3 w_\DE) \Big) \theta_\DE - k^2 \Big( \Phi + \frac{\delta p_\DE}{\rho_\DE (1+w_\DE)} \Big) = R_\DM {\cal M} \frac{w_\DE}{1+w_\DE} \theta_\DE\, ,
\end{aligned}
\end{equation}
where
\begin{equation}\label{eq: pressure perturbation}
    \delta p_\DE = c_{s,\DE}^2 \delta \rho_\DE + (p'_\DE - c_{s,\DE}^2 \rho'_\DE) \frac{\theta_\DE}{k^2}\, ,
\end{equation}
is the pressure perturbation. The physical sound speed squared $c_{s,\DE}^2$ (not to be confused with the adiabatic speed of sound $c_a^2 = p'/\rho'$) is unity for standard quintessence and it is the quantity that drives oscillations of the DE perturbation on small scales, leading to suppressed clustering of the species. Time derivatives of $p,\,\rho$ will depend on the interaction in our setup. 
Continuity and Euler equations of baryons are unchanged from the effective decouple scenario and the same applies for radiation where corrections are only generated by gravitational interaction.

To close the system we write the constraint equation for the gravitational potential following from Einstein equations
\begin{equation}\label{eq: momentum constraint}
    k^2 \Phi = - \frac{3}{2} \cH^2 \Big[ \delta + 3 \cH (1 + w) \frac{\theta}{k^2} \Big]\, ,
\end{equation}
where quantities with no labels are used for the total fluid system. In particular we have
\begin{equation}\label{eq: tot contrast}
    \delta = \frac{1}{\rho} \sum\limits_{I} \rho_I \delta_I\, ,~~~~~~~~~
    \theta = \frac{1}{\rho (1+w)} \sum\limits_{I} \rho_I (1 + w_I) \theta_I\, .
\end{equation}
We can derive analytical solutions in the sub-horizon limit during matter domination where time dependencies of coefficients can be more easily tracked. Adding the equations for baryons (b) we can define the density contrast of the total matter perturbation $\delta_m = (\rho_\DM \delta_\DM + \rho_b \delta_b)/\rho_m$ and the relative fluctuation $\delta_r = \delta_\DM - \delta_b$. We can then write second order differential equations for each species. In particular we expand on sub-horizon scales $k \gg \cH$ for which we can neglect $\delta_\DE$, but crucially not $\theta_\DE$. To see this we express $\delta_\DE$ from Euler equation \eqref{eq: DE continuity euler} and substitute into the continuity equation for DE. From Einstein constraint equations we can also get rid of $\Phi$ and the continuity equation for DE reduces to
\begin{equation}\label{eq: sub-horizon velocity DE}
    \theta_\DE \approx - \frac{R_\DM}{1+w_\DE} {\cal M} \delta_\DM\, ,
\end{equation}
Equation \eqref{eq: sub-horizon velocity DE} in terms of the original scalar field description would translate into $k^2 \delta \DE \approx -a^2 \rho_\DM \partial_\DE \ln m_\DM \delta_\DM$. Substituting equation \eqref{eq: sub-horizon velocity DE} into the Euler equation of DE (\ref{eq: DE continuity euler}), we obtain $\delta_\DE \sim \mathcal{O}((\cH/k)^2 \delta_\chi)$. This implies that DE density perturbations can be neglected. Intuitively, DE is a relativistic species whose dynamics on small scales is well approximated by a harmonic oscillator with $\omega^2 = c_{s,\DE}^2 k^2$. In standard quintessence that we consider in this work, this term is the dominant contribution even in the presence of the interaction that manifests itself mainly through a drag in Euler equation for DM \eqref{eq: DM continuity euler}.

Once the DE contrast is neglected, we can obtain second order equations for $\delta_m$, $\delta_r$ and $\Phi$,
\begin{equation}\label{eq: m order 2 sub-horizon}
\begin{aligned}
    \delta_{m,NN} + \Big( 1 + \frac{\cH_N}{\cH} +& f_\DM \frac{\cal M}{\cal H} \Big) \delta_{m,N} - \Big( \frac{3}{2}\frac{R_\DM}{R_\DM + f_\DM} + \frac{f_\DM R_\DM}{1+w_\DE}\frac {{\cal M}^2}{{\cal H}^2} \Big) \delta_m = \\
    & = f_\DM (1 - f_\DM) \Big\{ \frac{\cal M}{\cal H} \delta_{r,N} + \Big[ \frac{{\cal M}_N}{\cal H} + \frac{\cal M}{\cal H} + \Big( 1 - f_\DM + \frac{R_\DM}{1+w_\DE} \Big) \frac {{\cal M}^2}{{\cal H}^2} \Big] \delta_r \Big\}\, ,
\end{aligned}
\end{equation}
where we introduced $f_\DM = \rho_\DM / \rho_m$ and switched to the e-fold time variable $N=\ln a$. We immediately recognize the Jeans term appearing in the first term multiplying $\delta_m$. In addition, the time variation of the mass generates a friction term and a modification to the Jeans term. The former gives a lower friction (${\cal M}/{\cal H} < 0$) which enhances clustering while the latter has no definite sign and can in principle lead to different behaviours. In the above equation we also retained the relative perturbations, since it is not immediately clear to conclude that its contribution can be neglected. Note that the mass also enters each term in the fractions $f_\DM, \, R_\DM$ and $w_\DE$ but not in $\cH$ by construction.
The equation for the relative difference reads
\begin{equation}\label{eq: r order 2 sub-horizon}
\begin{aligned}
    \delta_{r,NN} + \Big( 1 + \frac{\cH_N}{\cH} + (1- f_\DM) \frac{\cal M}{\cal H} \Big) \delta_{r,N} - (1 - f_\DM) \lm_{N}^2 &\Big( f_\DM + \frac{R_\DM}{1+w_\DE} \Big) \delta_r = \\
    & = - \frac{\cal M}{\cal H} \delta_{m,N} + \frac{R_\DM}{1+w_\DE} \frac{\lm^2}{\cH^2} \delta_m \, .
\end{aligned}
\end{equation}
Finally the equation for the gravitational potential is
{\small
\begin{equation}\label{eq: Phi order 2 sub-horizon}
\begin{aligned}
    \Phi_{NN} +& \Big( 3 + \frac{\cH_N}{\cH} - f_\DM \frac{\cal M}{\cal H} \Big) \Phi_N + \Big\{ 1 + 2 \frac{\cH_N}{\cH} + \frac{3}{2}\frac{f_\DM(1+w_\DE)}{R_\DM + f_\DM} - f_\DM \frac{{\cal M}_N}{\cal H} - 2 f_\DM \frac{\cal M}{\cal H} - f_\DM \Big[ 1 - f_\DM + \frac{R_\DM}{1+w_\DE} \Big] \frac{\lm^2}{\cH^2} \Big\} \Phi = \\
    & = -\frac{3}{2} \frac{\cH^2}{k^2} \frac{R_\DM f_\DM (1- f_\DM)}{R_\DM + f_\DM} \Big\{ \frac{\lm }{\cH} \delta_{r,N} + \Big[ \frac{\lm_N}{\cH} + \frac{\lm}{\cH} + \Big( 1 - f_\DM + \frac{R_\DM}{1+w_\DE} \Big) \frac{\lm^2}{\cH^2} \Big] \delta_r \Big\}\, .
\end{aligned}
\end{equation}
}
In the above in particular we see that in general we need to retain the source since the Poisson constraint gives $k^2 \Phi \sim \cH^2 \delta_m$, so that if $\delta_m \sim \delta_r$ this term could be important.
We can now restrict to matter domination where most of the terms simplify, for example we have $\cH_N/\cH = -1/2$. To remain general, we assume here the following implicit power-law expansion of the mass
\begin{equation}\label{eq: early mass}
    g_{\chi} = 1 - \p a^n \,,
\end{equation}
where this expression is intended as a Taylor expansion at early times that could be adapted to a specific parametrization. For example the CDE$_{\rm linear}$ case corresponds to $n=1$ and $\p = \alpha$, while the CDE$_{\rm late}$ to $n=4$ and $\p = \alpha / a_t^4$.

Combining \eqref{eq: early mass} into \eqref{eq: m order 2 sub-horizon}, \eqref{eq: r order 2 sub-horizon} and \eqref{eq: Phi order 2 sub-horizon} we can find approximate solutions as a power series in $\p a^n$. We thus search for solutions of type $X=X_0 + \p a^n \Delta X + \mathcal{O}(a^{n+1})$ for $X=\delta_m, \delta_r, \Phi$ and solve each order separately. At leading order we find the standard solution of the effective model
\begin{equation}
\begin{aligned}
    & \delta_m^{\rm eff} = C_{m,1} a + C_{m,2} a^{-3/2}\, ,\\
    & \delta_r^{\rm eff} = C_{r,1} + C_{r,2} a^{-1/2}\, ,\\
    & \Phi^{\rm eff} = C_{\Phi,1} + C_{\Phi,2} a^{-5/2}\, .
\end{aligned}
\end{equation}
These solutions are general and expressed in terms of some integration constants $C_{I,i}$. If we focus on the adiabatic growing mode we can neglect the decaying contributions and set $C_{m,2}, \, C_{r,2}, \, C_{\Phi,2} = 0$. If we further assume that at some initial time $\delta_{m,\star} = \delta_{b,\star}$ then we can also set $C_{r,1} = 0$ for which we get $\delta_{r}^{\rm eff} = 0$.

The first correction is then expressed in terms of the effective solution. Putting everything together we get
\begin{equation}\label{eq: linear sol vs eff}
\begin{aligned}
    & \delta_m = \delta_m^{\rm eff} \Big[ 1 + \frac{2n (n+1)-3}{n(2n +5)} \frac{\Omega_{\rm DM}}{\Omega_{\rm DM} + \Omega_b} \p a^n \Big] + \mathcal{O}(a^{n+1})\, ,\\
    & \delta_r = \delta_m^{\rm eff} \frac{2n}{2n+3} \xi a^n + \mathcal{O}(a^{n+1})\, ,\\
    & \Phi = \Phi^{\rm eff} \Big[ 1 - \frac{3 (n+1)}{n (2n +5 )} \frac{\Omega_{\rm DM}}{\Omega_{\rm DM} + \Omega_b} \xi a^n \Big] + \mathcal{O}(a^{n+1})\, .
\end{aligned}
\end{equation}
These solutions are particularly instructive. The energy density contrast of total matter is enhanced during matter domination and is scale invariant which leads to a scale invariant enhancement of the matter power spectrum
\begin{equation}
    P_{m}^{\rm lin} (a , k) = P_{m,{\rm eff}}^{\rm lin}(a,k) \Big[ 1 + 2 \frac{2n (n+1)-3}{n(2n +5)} \frac{\Omega_{\rm DM}}{\Omega_{\rm DM} + \Omega_b} \p a^n \Big] + \mathcal{O}(a^{n+1})\, .
\end{equation}
On the other hand, the gravitational potential is suppressed and this is important for CMB secondary effects such as lensing and ISW. Importantly, these two detectable signals are peaked around $z\sim 1 \div 3$ and are key observables to fully understand the preference for CDE$_{\rm late}$ w.r.t. CDE$_{\rm linear}$.

\section{Consistency of the LSS Analysis}\label{app: FS}

In this appendix, we derive the relevant perturbation equations and identify the contributions that motivate our treatment of the CDE model within the EFT.
In general the theoretical multipoles of the galaxy power spectrum are expressed as
\begin{equation}\label{eq: Pl def}
    P_\ell (k) = \frac{2 \ell + 1}{2} \int_{-1}^{+1} d\mu \, P_g^s(k,\mu) \mathcal{L}_\ell(\mu)\, ,
\end{equation}
where $\mu = \hat k \cdot \hat n$ is the cosine of the angle between the wavevector and the observed direction on the sky and $\mathcal{L}_\ell (\mu)$ is the $\ell$-th Legendre Polynomial (omitting Alcock-Paczynski distortions for simplicity). $P_g^s$ is the galactic power spectrum in redshift space and can be decomposed in tree-level (linear), one-loop, counterterms and stochastic contributions
\begin{equation}\label{eq: }
    P_g^s = P_g^{s,{\rm lin}} + P_g^{s,1-{\rm loop}} + P_g^{s,c} + P_g^{s,{\rm stoch}} \, .
\end{equation}
What is not captured by the standard linear theory studied in appendix \ref{app: analytic derivations} can be schematically incorporated in corrections
\begin{equation}
\begin{aligned}
    P_g^{s,{\rm lin}} &= \bar P_g^{s, {\rm lin}} + \Delta P_g^{s, {\rm lin}} \, ,\\
    P_g^{s,1-{\rm loop}} &= \bar P_g^{s, 1-{\rm loop}} + \Delta P_g^{s, 1- {\rm loop}} \, ,
\end{aligned}
\end{equation}
where we assume that the interaction does not generate independent counterterm or stochastic contributions with new momentum or angular dependence over the scales considered. Under this assumption, modifications to the coefficients of the standard EFT operators can be absorbed into the marginalized nuisance parameters 
.

The one-loop power spectrum is expressed in terms of kernel functions that give two contributions $P_{g,22}^s$ and $P_{g,13}^s$ whose expressions are given by
\begin{equation}\label{eq: 22 13 expressions}
\begin{aligned}
    P_{g,22}^{s} (k,\mu, z) &= 2 \int_{\v{q}} Z_2^2(\v{q},\v{k}- \v{q}) P_m^{\rm lin}(q,z) P_m^{\rm lin} (|\v{k}- \v{q}|,z)\, ,\\
    P_{g,13}^s (k,\mu, z) &= 6 Z_1(\v{k}) P_m^{\rm lin}(k,z) \int_{\v{q}} Z_3(\v{k},\v{q},-\v{q}) P_m^{\rm lin} (q,z)\, ,
\end{aligned}
\end{equation}
where the kernels $Z_i$ depend on the bias expansion and on the kernel functions $F_j, \, G_j$ whose variation w.r.t. EdS we will quantify in the next sections. See \cite{Chudaykin:2020aoj} for the full expressions.

\subsection{Bias Expansion}

Species-dependent interactions in the dark sector can generate relative density and velocity perturbations, introducing additional contributions to the bias expansion accounting for unresolved galaxy formation physics \cite{Amendola:2003wa, Bottaro:2023wkd}. For example, given that in CDE models there exists a relative motion between DM and baryons due to the fifth force, we might take the following bias expansion
\begin{equation}
\begin{aligned}
    \delta_g &= b_1 \delta_m + b_r \delta_r + b_\theta \frac{\theta_r}{\cH} + \text{non linear terms}\, ,\\
    \theta_g &= \theta_m + b_v \theta_r + \text{non linear terms}\, 
\end{aligned}
\end{equation}
\citep[e.g.,][]{Schmidt:2016coo}.
While additional bias operators can contribute at non-linear order, here we restrict our analysis to the impact of the new linear bias operators on the tree-level galaxy power spectrum. At one-loop order, we retain the standard bias expansion.

The bias $b_1$ is the standard linear bias parameter that accounts for how galaxy density traces the total matter density, while $b_r,\,b_\theta,\,b_v$ account for possible relative motion dependencies.
Since the redshift space galaxy density contrast can be computed from the Kaiser approximation
\begin{equation}
    \delta_g^s = \delta_g - \mu^2 \frac{\theta_g}{\cH}\, ,
\end{equation}
we get the following correction to the linear galaxy power spectrum
\begin{equation}
    \Delta P_g^{s, {\rm lin}} = 2 P_m^{\rm lin} (b_1 + f \mu^2) \Big[ b_r \frac{\delta_r}{\delta_m} + b_\theta \frac{\theta_r}{\cH \delta_m} - \mu^2 b_v \frac{\theta_r}{\cH \delta_m} \Big]\, ,
\end{equation}
where $f = d\ln\delta_m/d\ln a = d\ln D_+/d\ln a$ is the linear growth rate, with $D_+(a)$ being the scale-independent linear growth factor defined by $\delta_m(a,k) = D_+(a)\delta_{m,{\rm ini}}(k)$.
In our computations the growth rate is defined through equation \eqref{eq: growth rate def} to account for the interaction.
This could also be written as $f = - \theta_m / (\cH \delta_m)$ as differences from the previous expression are of order $\sim \mathcal{O}(a^{n+1})$ during matter domination from the expansion of the previous section.
Given that ratios of fluctuations are, at the sub-percent level of accuracy, very well described by scale-independent quantities in the range of $k$ measured by \textsc{DESI} , $b_r$ and $b_\theta$ can be largely reabsorbed in a definition of $b_1$ at each tracer redshift and we can thus incorporate their information in the latter free parameter. The same argument does not apply to $b_v$ due to the presence of $\mu^2$ and in general we would need to consider this contribution that induces a correction of the redshift space galaxy spectrum of
\begin{equation}\label{eq: b_v correction to P_g^s}
    \Delta P_g^{s,{\rm lin}}(z, k, \mu) = 2 b_v f \mu^2 (b_1 + f \mu^2) \frac{\theta_r}{\theta_m} P_m^{\rm lin}(z, k)\, .
\end{equation}
To get an estimate of the impact of neglecting a possible velocity bias, we analytically minimize the $\chi^2$ with respect to $b_v$, keeping all other parameters fixed.
To this end we consider the vector of theoretical predictions of the galaxy spectrum multipoles $\v{p}_{\rm th}(\v{\Theta})$ that depends on the parameter vector $\v{\Theta}$. Schematically we are considering $\v{p}_{\rm th}^{T} = ( P_0 (k_1), \dots , P_2 (k_1), \dots , P_4 (k_1), \dots )$ for each scale $k_i$ where measurements are taken. The $\chi^2$ expressed in terms of $b_v$ will then be given by
\begin{equation}\label{eq: chi2 b_v}
    \chi^2 (\v{\Theta},b_v) = (\v{p}_{\rm th} - \v{d} + b_v \v{\mathcal{V}})^T C^{-1} (\v{p}_{\rm th} - \v{d} + b_v \v{\mathcal{V}}) + \text{constant} \, ,  
\end{equation}
where $\v{d}$ is the data vector, $C$ is the covariance matrix\footnote{For this computation the covariance matrix is treated exactly as in the likelihood used for the MCMC, in particular marginalizing over all counterterms, stochastic parameters and the cubic bias $b_{\Gamma_3}$.} and
\begin{equation}\label{eq: b_v response in chi2}
    \v{\mathcal{V}}^T = (\mathcal{V}_0(k_1),\dots,\mathcal{V}_2(k_1),\dots,\mathcal{V}_4(k_1), \dots)\, ,\qquad \mathcal{V}_\ell = \frac{2 \ell + 1}{2} \int_{-1}^{+1} d\mu \, \frac{\partial P_g^{s, {\rm lin}}}{\partial b_v} \Big|_{b_v = 0} \mathcal{L}_{\ell} (\mu)\, ,
\end{equation}
is the response vector to a variation in $b_v$ directly based on \textsc{DESI} data and, since the correction \eqref{eq: b_v correction to P_g^s} is linear in $b_v$, does not depend on the velocity bias. 
The change in $\chi^2$ with respect to the $b_v=0$ configuration is then given by
\begin{equation}\label{eq: delta chi2 vs b_v}
    \Delta \chi^2_{b_v} = 2 b_v (\v{p}_{\rm th} - \v{d})^T C^{-1} \v{\mathcal{V}} + b_v^2 \v{\mathcal{V}}^T C^{-1} \v{\mathcal{V}}\, ,
\end{equation}
while minimizing \eqref{eq: chi2 b_v} w.r.t. $b_v$ gives
\begin{equation}\label{eq: b_v best}
    b_v^{\rm best} = - \frac{(\v{p}_{\rm th} - \v{d})^T C^{-1} \v{\mathcal{V}}}{\v{\mathcal{V}}^T C^{-1} \v{\mathcal{V}}}\, .
\end{equation}
Applying equations \eqref{eq: delta chi2 vs b_v} and \eqref{eq: b_v best} to the best fit of our CDE models and assuming a single velocity bias for all \textsc{DESI} tracers we find
\begin{equation}\label{eq: variation of chi2 b_v}
    b_v^{\rm best} = \left\{ \begin{aligned}
        & -0.080 \pm 0.270 &\quad& \Rightarrow \quad \Delta \chi^2_{b_v} = -0.09 &\quad& \text{CDE}_{\rm linear}\, ,\\
        & -0.087 \pm 0.266 &\quad& \Rightarrow \quad \Delta \chi^2_{b_v} = -0.11 &\quad& \text{CDE}_{\rm late}\, ,
    \end{aligned}
    \right.
\end{equation}
where the errors have been estimated from the local curvature of the likelihood with respect to $b_v$, $\sigma_{b_v} = (\v{\mathcal{V}}^T C^{-1} \v{\mathcal{V}})^{-1/2}$, with other parameters fixed.
Result \eqref{eq: variation of chi2 b_v} means that velocity bias is consistent with zero and with negligible variation in significance of the fit. Posterior distributions, on the other hand, might be affected in principle by not properly including $b_v$. It is immediate to realize that we could in principle reabsorb the velocity bias in the growth function $f$ by virtue of $\theta_r / \theta_m$ being scale invariant that would make $b_v$ degenerate with the growth function. However, complementary cosmological observations, such as CMB and CMB lensing, independently constrain the underlying growth history and can therefore partially break this degeneracy.

\subsection{1-loop Corrections}

To quantify the corrections introduced in the one-loop power spectrum we need the non-linear equations for the CDE model that can be obtained from equations \eqref{eq: energy-momentum conservation DM-DE} and \eqref{eq: four-vector current} (see also \cite{Silva:2025bnn} for a related analysis, although without a fifth force by construction). Keeping the full non-linear dependence of the mass implicit we can write
\begin{equation}
\begin{aligned}
    & \nabla_\mu (\rho_\DM u_\DM^\mu) = \rho_\DM u_\DM^\mu \nabla_\mu \ln m_\DM\, ,\\
    & u_\DM^\mu \nabla_\mu u_\DM^\nu = -(g^{\lambda \nu} + u_\DM^\lambda u_\DM^\nu) \nabla_\lambda \ln m_\DM\, .
\end{aligned}
\end{equation}

Writing $\theta_I = \vec{\partial} \cdot \v{v}_I$ we can expand the above equations as
\begin{equation}
\begin{aligned}
    & \delta'_\DM + \theta_\DM = - \nabla \cdot (\delta_\DM \v{v}_\DM) + (1 + \delta_\DM) \big[ (\delta \ln m_\DM)' + \v{v}_\DM \cdot \nabla \delta \ln m_\DM \big]\, ,\\
    & \theta'_\DM + (\cH + {\cal M}) \theta_\DM + \nabla^2 \Phi + \nabla^2 \delta \ln m_\DM = - \nabla \cdot [ (\v{v}_\DM \cdot \nabla) \v{v}_\DM ] - \nabla \cdot \{ [(\delta \ln m_\DM)' + \v{v}_\DM \cdot \nabla \delta \ln m_\DM] \v{v}_\DM \}\, .
\end{aligned}
\end{equation}
Analogous equations hold for baryons without $\lm$ or $\delta \ln m_\DM$ .
On sub-horizon scales one can show that
\begin{equation}\label{eq: sub-horizon delta M}
    k^2 \delta \ln m_\DM \approx - \frac{R_\DM}{1+w_\DE} {\cal M}^2 \delta_\DM\, , 
\end{equation}
which is analogous to equation \eqref{eq: sub-horizon velocity DE} once noticed that $\theta_\DE = k^2 \delta \ln m_\DM /{\cal M}$ from the field-fluid correspondence.
Equation \eqref{eq: sub-horizon delta M} allows to neglect the mass source in the continuity equation, but importantly does not allow the same for the Euler equation for which only the new terms on the r.h.s. can be neglected.
Going to Fourier space, and using the time variable $N=\ln a$, we can again change variables to those of total matter and relative component. We arrive at
\begin{equation}\label{eq: SPT non linear m}
\begin{aligned}
    & \delta_{m,N}(\v{k}) + \frac{\theta_m(\v{k})}{\cH} = f_\DM (1- f_\DM) \frac{\cal M}{\cal H} \delta_r(\v{k}) - \int_{\v{q}} \alpha_{\rm spt} (\v{q}, \v{k}-\v{q}) \Big[ \frac{\theta_m(\v{q})}{\cH} \delta_m(\v{k}-\v{q}) + f_\DM (1- f_\DM) \frac{\theta_r (\v{q})}{\cH} \delta_r(\v{k}-\v{q}) \Big]\, ,\\
    & \frac{\theta_{m,N} (\v{k})}{\cH} + \Big[ 1 + f_\DM \frac{\cal M}{\cal H} \Big] \frac{\theta_m(\v{k})}{\cH} + \Big[ \frac{3 R_\DM}{2 (R_\DM+ f_\DM)} + \frac{f_\DM R_\DM}{1+w_\DE}\frac {{\cal M}^2}{{\cal H}^2} \Big] \delta_m(\v{k}) = - \frac{f_\DM R_\DM (1-f_\DM)}{1+w_\DE}  \frac {{\cal M}^2}{{\cal H}^2} \delta_r(\v{k}) - \\
    & \hspace{5cm} - \int_{\v{q}} \beta_{\rm spt} (\v{q},\v{k}-\v{q}) \Big[ \frac{\theta_m(\v{q})}{\cH} \frac{\theta_m(\v{k}-\v{q})}{\cH} +f_\DM (1-f_\DM) \frac{\theta_r(\v{q})}{\cH} \frac{\theta_r(\v{k}- \v{q})}{\cH} \Big]\, ,
\end{aligned}
\end{equation}
where
\begin{equation}
    \alpha_{\rm spt} (\v{q},\v{p}) = \frac{(\v{q} + \v{p}) \cdot \v{q}}{q^2}\, , \qquad \beta_{\rm spt}(\v{q}, \v{p}) = \frac{|\v{q}+ \v{p}|^2 (\v{q} \cdot \v{p})}{2 q^2 p^2}\, ,
\end{equation}
are the standard perturbation theory vertices and integrations over $\v{q}$ implicitly include the overall momentum conservation.
Retaining terms up to first order in $\p a^n$, we neglect the relative mode contributions, which enter at order $\p^2 a^{2n}$ in the regime considered. We can thus rewrite equations \eqref{eq: SPT non linear m} as
\begin{equation}\label{eq: spt non linear m reduced}
\begin{aligned}
    \delta_{m,N}(\v{k}) + \frac{\theta_m(\v{k})}{\cH} &= - \int_{\v{q}} \alpha_{\rm spt} (\v{q}, \v{k}-\v{q}) \frac{\theta_m(\v{q})}{\cH} \delta_m(\v{k}-\v{q})\, ,\\
    \frac{\theta_{m,N} (\v{k})}{\cH} + \Big[ 1 + f_\DM \frac{\cal M}{\cal H} \Big] \frac{\theta_m(\v{k})}{\cH} + \Big[ \frac{3 R_\DM}{2 (R_\DM + f_\DM)} + \frac{f_\DM R_\DM}{1+w_\DE} \frac {{\cal M}^2}{{\cal H}^2} \Big] \delta_m(\v{k}) &= - \int_{\v{q}} \beta_{\rm spt} (\v{q},\v{k}-\v{q}) \frac{\theta_m(\v{q})}{\cH} \frac{\theta_m(\v{k}-\v{q})}{\cH}\, .
\end{aligned}
\end{equation}
Each perturbative solution is then expressed through a kernel function that encodes interactions of the r.h.s of the above expressions.
We write
\begin{equation}
\begin{aligned}
    \delta_m^{(j)}(\v{k}) &= D_+^j \int_{\v{q}_1, \dots \v{q}_j} F_j(a,\v{q}_1 , \dots , \v{q}_j) \prod\limits_{i=1}^{j} \delta_{m,{\rm ini}} (\v{q}_i)\, ,\\
    \frac{\theta_m^{(j)}(\v{k})}{\cH} &= - f D_+^j \int_{\v{q}_1, \dots \v{q}_j} G_j(a,\v{q}_1 , \dots , \v{q}_j) \prod\limits_{i=1}^{j} \delta_{m,{\rm ini}} (\v{q}_i)\, ,
\end{aligned}
\end{equation}
with $\delta_{m,{\rm ini}}(\v{p})$ being the initial condition and $D_+$ the growth function of the adiabatic growing mode ($f = (\ln D_+)_N$).
We can recursively solve each kernel making use of
\begin{equation}
\begin{aligned}
    \Big[ D_+^j F_j \Big]_N &= D_+^j \Big[ jf F_j + F_{j,N} \Big] \, ,\\
    \frac{1}{\cH}\Big[ -\cH f D_+^j G_j \Big]_N &= - D_+^j \Big[ f G_{j,N} + \Big( j f^2 + f_{N} + f \frac{\cH_N}{\cH} \Big) G_j \Big]\, ,
\end{aligned}
\end{equation}
which, when substituted into \eqref{eq: spt non linear m reduced} give the following recursion
\begin{equation}
\begin{aligned}
    \Big[ j f F_j + F_{j,N} \Big] - f G_j &= f \sum\limits_{i=1}^{j-1} \alpha_{i,j-i}^{\rm spt} G_i F_{j-i}\, ,\\
    \frac{G_{j,N}}{f} + (j-1) G_j + \frac{1}{f^2} \Big[ \frac{3 R_\DM}{2 (R_\DM+f_\DM)} + \frac{f_\DM R_\DM}{1+w_\DE} \frac {{\cal M}^2}{{\cal H}^2} \Big](G_j - F_j) &= \sum\limits_{i=1}^{j-1} \beta_{i,j-i}^{\rm spt} G_i G_{j-i}\, ,
\end{aligned}
\end{equation}
with $\alpha_{i,j-i}^{\rm spt} = \alpha_{\rm spt} (\v{q}_1 + \dots + \v{q}_i, \v{q}_{i+1} + \dots + \v{q}_j)$ and analogous for $\beta_{\rm spt}$. We explicitly see that the fifth force modifies the kernel evolution through the $\sim {\cal M}^2/{\cal H}^2$ on the l.h.s. of the second equation.
We can now estimate the size of the corrections due to the mass with respect to the standard EdS kernels. The EdS kernels are
\begin{equation}\label{eq: EdS kernels}
\begin{aligned}
    F_2^{\rm EdS} &= \frac{5}{7} \alpha_{\rm spt}^{\rm sym} + \frac{2}{7} \beta_{\rm spt}\, ,\\
    G_2^{\rm EdS} &= \frac{3}{7} \alpha_{\rm spt}^{\rm sym} + \frac{4}{7} \beta_{\rm spt}\, ,
\end{aligned}
\end{equation}
where $\alpha_{\rm spt}^{\rm sym} = (\alpha_{\rm spt}(\v{q},\v{p}) + \alpha_{\rm spt}(\v{p},\v{q}))/2$ is the symmetric vertex coming from defining $F_j (\v{q},\v{p}) = F_j (\v{p},\v{q})$.

Writing $F_2 = F_2^{\rm EdS} + \Delta F_2$ and similar for $G_2$, we get the following differential system for $j=2$
\begin{equation}\label{eq: j=2 kernels evo}
\begin{aligned}
    \frac{\partial \Delta F_2}{\partial \ln D_+} + 2 \Delta F_2 - \Delta G_2 &= 0 \, ,\\
    \frac{\partial \Delta G_2}{\partial \ln D_+} + (1 + E) \Delta G_2 - E \Delta F_2 &= \frac{2}{7} \Delta E (\alpha_{\rm spt}^{\rm sym} - \beta_{\rm spt})\, ,
\end{aligned}
\end{equation}
with
\begin{equation}\label{eq: departure from EdS}
    E = \frac{3 R_\DM}{2 f^2 (R_\DM+f_\DM)} + \frac{f_\DM R_\DM }{f^2 (1+w_\DE)} \frac {{\cal M}^2}{{\cal H}^2} \, ,\qquad \Delta E = E - \frac{3}{2}\, ,
\end{equation}
representing the departure from EdS in the kernel evolution including the interaction .
In general equation \eqref{eq: departure from EdS} contains two terms: one that quantifies corrections arising from not being in pure matter domination for the entire evolution
\begin{equation}
    \Delta E_{\rm EdS} = \frac{3 R_\DM}{2 f^2 (R_\DM+f_\DM)} -\frac{3}{2}\, ,
\end{equation}
and one that accounts for the fifth force
\begin{equation}
    \Delta E_{\rm CDE} = \frac{f_\DM R_\DM }{f^2 (1+w_\DE)} \frac {{\cal M}^2}{{\cal H}^2}\, .
\end{equation}


\begin{figure}[htbp]
    \centering
    \includegraphics[width=0.7\linewidth]{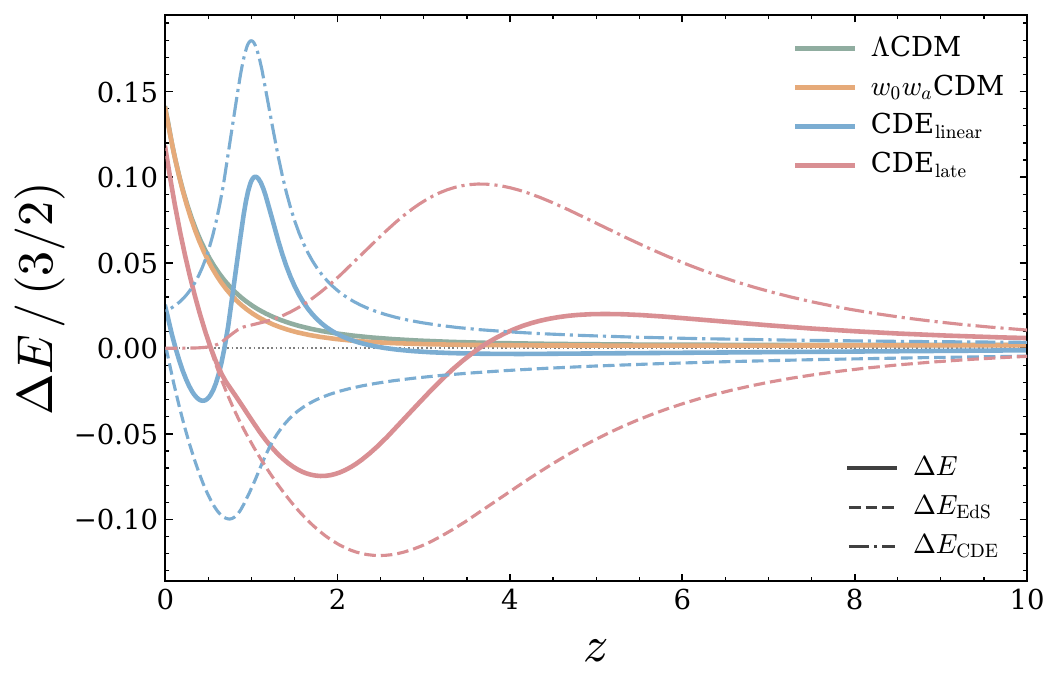}
    \caption{Relative departure of the coefficient $E$ from its EdS 
    value, $E_{\rm EdS}=3/2$, as a function of redshift for the 
    best-fit cosmologies obtained from the CMB+BAO+SN+Lens+FS 
    dataset combination. For the CDE models, the dashed and 
    dash-dotted lines show the contributions $\Delta E_{\rm EdS}$ 
    and $\Delta E_{\rm CDE}$, respectively, while the solid 
    lines represent their sum. The two contributions have 
    opposite signs over a broad redshift range, resulting in 
    a partial cancellation that reduces the departure from 
    the EdS approximation.}
    \label{fig:E corr kernels}
\end{figure}

The former is also neglected in the standard implementation of \textsc{CLASS-PT} and so it is also neglected in $\Lambda$CDM and $w_0w_a$CDM, although formally depending on the interaction, while the latter is only present in CDE models. A comparison of the different contributions is shown in figure \ref{fig:E corr kernels}. Interestingly, there is an important cancellation between the two contributions in CDE models that sum up to a departure of roughly $\sim 10\%$ in the redshift range of interest.
For $j=3$ we get instead
\begin{equation}\label{eq: j=3 kernels evo}
\begin{aligned}
    \frac{\partial \Delta F_3}{\partial \ln D_+} + 3 \Delta F_3 - \Delta G_3 &= \Delta S_{F_3} \, ,\\
    \frac{\partial \Delta G_3}{\partial \ln D_+} + (2 + E) \Delta G_3 - E\Delta F_3 &= \Delta S_{G_3} + \Delta E (F_3^{\rm EdS} - G_3^{\rm EdS})\, ,
\end{aligned}
\end{equation}
where 
\begin{equation}
\begin{aligned}
    \Delta S_{F_3} &= \alpha_{1,2}^{\rm spt} \Delta F_2(\v{q}_2,\v{q}_3) + \alpha_{2,1}^{\rm spt} \Delta G_2(\v{q}_1,\v{q}_2)\, ,\\
    \Delta S_{G_3} &= \beta_{1,2}^{\rm spt} \Delta G_2(\v{q}_2,\v{q}_3) + \beta_{2,1}^{\rm spt} \Delta G_2(\v{q}_1,\v{q}_2)\, .
\end{aligned}
\end{equation}
We can numerically solve equations \eqref{eq: j=2 kernels evo}, \eqref{eq: j=3 kernels evo} and compute the deviation in $\chi^2$ to assess whether it is justified to neglect such corrections in the main analysis.
Evaluating these corrections at the best-fit points of our main analysis gives
\begin{equation}\label{eq: delta chi2 kernels}
    \Delta \chi^2_{1-{\rm loop}} = \left\{ \begin{aligned}
        & -0.06 &\quad& \text{CDE}_{\rm linear}\, ,\\
        & + 0.10 &\quad& \text{CDE}_{\rm late}\, ,
    \end{aligned}
    \right.
\end{equation}
meaning that the impact of non-linear corrections in the analysis can be neglected without compromising the results. The way the kernels enter the predicted one-loop power spectrum is detailed in \cite{Chudaykin:2020aoj}.

\pagestyle{plain}
\bibliographystyle{JHEP}
\small
\bibliography{biblio}

\end{document}